\documentclass[aps,prb,reprint,superscriptaddress,amsmath,amssymb,nofootinbib,longbibliography]{revtex4-2}
\usepackage{graphicx}
\usepackage[utf8]{inputenc}
\usepackage[T1]{fontenc}
\usepackage[dvipsnames]{xcolor}
\usepackage{tikz}
\usetikzlibrary{arrows.meta, positioning}

\usepackage{hyperref}
\hypersetup{colorlinks,citecolor=blue,linkcolor=blue,urlcolor=blue}

\newcommand{\BS}{Bi$_2$Se$_3$}
\newcommand{\rbf}{\mathbf{r}}
\newcommand{\vbf}{\mathbf{v}}
\newcommand{\Bbf}{\mathbf{B}}
\newcommand{\Ebf}{\mathbf{E}}
\newcommand{\kbf}{\mathbf{k}}
\newcommand{\abf}{\mathbf{a}}
\newcommand\abs[1]{\left|#1\right|}

\begin{document}

\title{Angular lensing and momentum reconstruction in magneto-ARPES}

\author{Huu-Thong Le}
\email{thl5114@psu.edu}
\affiliation{Department of Physics, The Pennsylvania State University, University Park, Pennsylvania, 16802 USA}

\author{Jairo Obando-Guevara}
\affiliation{Department of Physics, The Pennsylvania State University, University Park, Pennsylvania, 16802 USA}

\author{Dezhe Jin}
\affiliation{Department of Physics, The Pennsylvania State University, University Park, Pennsylvania, 16802 USA}
\affiliation{Center for Theory of Emergent Quantum Matter, The Pennsylvania State University, University Park, Pennsylvania 16802, USA}

\author{Heike Pfau}
\affiliation{Department of Physics, The Pennsylvania State University, University Park, Pennsylvania, 16802 USA}

\author{Chaoxing Liu}
\email{cxl56@psu.edu}
\affiliation{Department of Physics, The Pennsylvania State University, University Park, Pennsylvania, 16802 USA}
\affiliation{Center for Theory of Emergent Quantum Matter, The Pennsylvania State University, University Park, Pennsylvania 16802, USA}

\date{\today}

\begin{abstract}

Integrating an in situ magnetic field into angle-resolved photoemission spectroscopy (ARPES) enables direct measurements of how the field modifies the sample's electronic structure, but the field also deflects the emitted photoelectrons and distorts the measured momentum distribution. We develop an analytical theory of this angular lensing and a reconstruction protocol for extracting the field-dependent spectral function, with particular attention to the conditions that limit reliable momentum reconstruction. The theory explains the scaling between magnetic field and photoelectron kinetic energy and relates the contraction and rotation of momentum-space images to the magnetic-field profile. It also identifies angular focusing conditions, under which electrons emitted at different small angles arrive in nearly the same direction, making reconstruction highly sensitive to measurement errors. A change of photon energy or an applied bias voltage shifts these focusing conditions away from the magnetic field chosen for measurement. The theory also quantifies how a finite beam spot broadens the measured momentum distribution. The reconstruction protocol uses precomputed trajectory simulations to recover emission momenta from measured arrival angles, provided that the contributing emission angles lie within the one-to-one region of the angular mapping. Together, these results provide a framework for correcting magnetic-field-induced distortions and selecting experimental conditions for resolving field-induced changes in electronic structure.
\end{abstract}

\maketitle

\section{Introduction}

\begin{figure}[t]
\centering
\includegraphics[width=\linewidth]{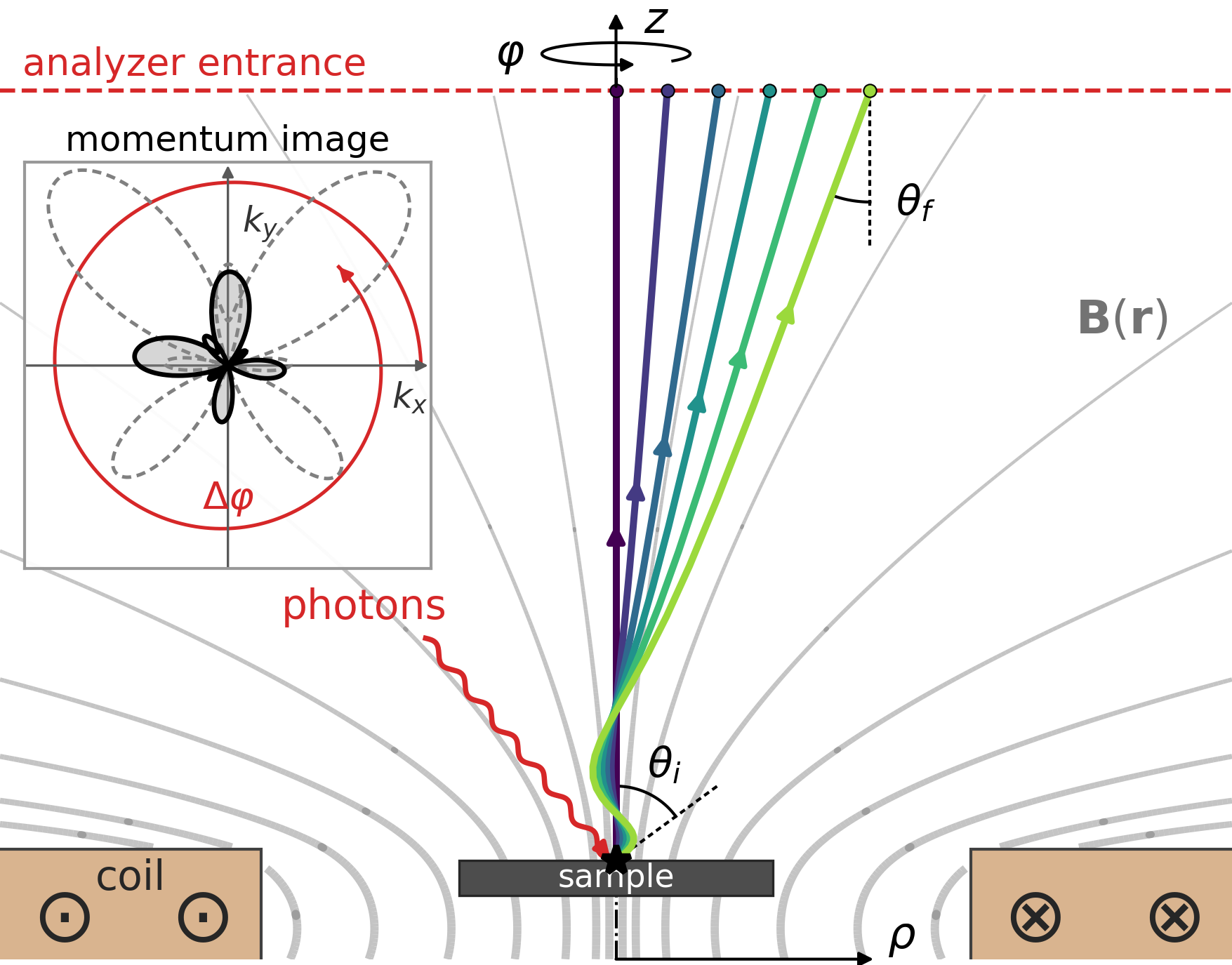}
\caption{\textbf{Magneto-ARPES setup.}
Side view of the magneto-ARPES chamber, with grey lines denoting the coil field $\Bbf(\rbf)$. Incoming photons (wavy red line) eject photoelectrons from the sample into a fan of emission angles $\theta_i$ (color-coded, dark to light for increasing $\theta_i$). The photoelectrons travel to the analyzer entrance (red dashed) and arrive at angles $\theta_f$. Inset: the original emission pattern (grey dashed) and its recorded momentum image at the analyzer (black); an emitted momentum $(k_x,k_y)$ moves inward as $\theta_i$ contracts to $\theta_f$ and rotates by $\Delta\varphi$ (red spiral).}
\label{fig:setup}
\end{figure}

Angle-resolved photoemission spectroscopy (ARPES) maps the energy- and momentum-resolved single-particle spectral function and is central to the study of quantum materials \cite{Damascelli_2004,sobota_2021,boschini_2024}. Magneto-ARPES extends this technique by introducing an in situ magnetic field, opening a route to resolve how magnetic fields modify electronic states and tune symmetry-breaking, superconducting, and topological phases \cite{huang_2023,ryu_2023,Li_2025}. A recent demonstration revealed a momentum-selective electronic response associated with symmetry breaking in the charge-density-wave state of the kagome superconductor CsV$_3$Sb$_5$ \cite{huang_2026}. The price to pay is that the field does not end at the sample surface: it extends into the vacuum between the sample and the analyzer and deflects the photoelectrons on their way (Fig.~\ref{fig:setup}). A field of a few millitesla at the sample is enough to rotate and contract the recorded momentum distribution and to broaden the spectra \cite{huang_2023}. To extract the intrinsic magnetic-field-induced changes in the electronic band structure of the sample, it is therefore necessary to correct for these trajectory distortions by reconstructing the photoelectron emission momenta at the sample from their measured arrival directions.

Our previous work demonstrated that correcting for these trajectory distortions enables the reconstruction of the band structure of \BS~with high momentum resolution over a range of magnetic fields \cite{obando_2026}.
Whereas the correction in that work relied solely on numerical trajectory simulations, here we develop an analytical theory of angular lensing and a general protocol for reconstructing the emission momenta in magneto-ARPES. The scaling between field and kinetic energy found in the simulations of Ref.~\cite{obando_2026} follows from an exact symmetry of the equations of motion. For small emission angles, the contraction and the rotation of the momentum image are determined by the on-axis field alone, through a single linear equation for the electron orbit. The angular lensing by the coil field is non-monotonic: the photoelectrons do not arrive at steadily smaller angles as the field grows. Instead, at a discrete set of critical fields, those emitted at small angles all arrive almost parallel to the coil axis, a condition we call an \textit{angular focus}, and between the critical fields their arrival angles recover. Near an angular focus, the strong contraction of the arrival angles makes momentum reconstruction highly sensitive to measurement errors. We determine the critical magnetic fields at which angular focusing occurs by solving the orbit equation analytically for a point dipole field and numerically for a coil field. Away from the angular foci, our reconstruction protocol tabulates the contraction and the rotation once for a given instrument and then inverts them pixel by pixel for each measured image. We show that the field also converts the size of the beam spot into a broadening of the arrival angles. We validate the reconstruction on model spectra that change with the field. A change of photon energy or an applied bias voltage shifts the angular foci away from the magnetic field chosen for measurement. Finally, we derive a lower bound on the magnetic-field strength of the first angular focus, which guides coil design to move this focus to higher fields, thereby widening the range of fields free of angular foci.

The paper is organized as follows. Section~\ref{sec:theory} develops the theory of angular lensing: the equations of motion and the scaling law (Sec.~\ref{subsec:eom}), the paraxial contraction and rotation laws (Sec.~\ref{subsec:paraxial}), and the angular foci of a point dipole field (Sec.~\ref{subsec:dipole_lens}). Section~\ref{sec:reconstruction} constructs the reconstruction protocol (Sec.~\ref{subsec:reconstruction_protocol}), establishes when the angular mapping is invertible (Sec.~\ref{subsec:shifting_foci}), derives the broadening from a finite beam spot and validates the reconstruction on model spectra (Sec.~\ref{subsec:spot}), and derives a design criterion for the magnetic field and shows how a bias voltage shifts the angular foci (Sec.~\ref{subsec:coil_design}). Section~\ref{sec:conclusion} discusses the experimental relevance and the limitations of the protocol, and the extensions they suggest.

\section{Theory of angular lensing}
\label{sec:theory}
\subsection{Equation of motion and scaling law}
\label{subsec:eom}
In the magneto-ARPES chamber, we align the $z$ axis with the coil axis, pointing from the sample at $z=z_i$ to the analyzer entrance plane at $z=z_f$, as shown in Fig.~\ref{fig:setup}. A photoelectron of charge $q$ and mass $m$ traveling between the two planes is described by the non-relativistic equations of motion
\begin{align}
\dot{\rbf}=\vbf,\qquad m\,\dot{\vbf} = q\,\Ebf + q\,\vbf\times\Bbf(\rbf),
\label{eq:eom}
\end{align}
where $\rbf$ and $\vbf$ are the position and the velocity of the electron, $\Bbf(\rbf)$ is the static coil field, and $\Ebf = E\,\hat{\mathbf{z}}$ with $E=V_\mathrm{bias}/(z_f-z_i)$ is the field of the bias voltage $V_\mathrm{bias}$, the electric potential of the sample relative to the analyzer, which we take to be homogeneous over the flight path. The electron's kinetic energy in ARPES typically does not exceed $100$\,eV, which is $2\times10^{-4}$ of its rest energy $mc^2$, so relativistic corrections are negligible. A photoelectron leaves the sample with initial kinetic energy $K_i = \frac{1}{2}m \vbf_i^2$ and velocity direction $\vbf_i/\abs{\vbf_i}=(\sin\theta_i\cos\varphi_i,\,\sin\theta_i\sin\varphi_i,\,\cos\theta_i)$. It arrives at the analyzer plane with angles $(\theta_f,\varphi_f)$ of its final velocity $\vbf_f$ and final kinetic energy $K_f = K_i + qV_\mathrm{bias}$. Equation~\eqref{eq:eom} is first order in time, so a trajectory is uniquely determined by its phase-space point $(\rbf,\vbf)$ at any single time. The analyzer, however, measures only the final velocity of each photoelectron and not its arrival position $\rbf_f$ in the entrance plane. Therefore, the trajectory cannot be integrated backward to the emission angles; they have to be reconstructed instead by inverting the mapping from emission to arrival directions, $(\theta_i,\varphi_i)\mapsto(\theta_f,\varphi_f)$.

The motion in any static magnetic field $\Bbf$ and electric field $\Ebf$ has an exact scaling symmetry. If $\rbf(t)$ solves Eq.~\eqref{eq:eom}, then for any positive, dimensionless factor $\lambda$, the time-rescaled trajectory $\rbf(\lambda t)$ solves it with the fields rescaled as $\Bbf\to\lambda\Bbf$ and $\Ebf\to\lambda^2\Ebf$. The trajectory $\rbf(\lambda t)$ traces the same spatial path with the velocity multiplied by $\lambda$ at every point, so the kinetic energy at emission rescales as $K_i\to\lambda^2K_i$. For a given emission point and emission angles, the orbit and hence the final angles $\theta_f$ and $\varphi_f$ are invariant under this simultaneous rescaling of field strengths and kinetic energy,
\begin{align}
\{\theta_f, \varphi_f\} (B_i,K_i,E) = \{\theta_f, \varphi_f\}
\Big(\frac{B_i}{\sqrt{K_i}},\frac{E}{K_i}\Big),
\label{eq:scaling_law}
\end{align}
where $B_i\equiv B_z(0,z_i)$ is the field on the axis at the sample, which sets the overall strength of a field of fixed profile $\Bbf(\rbf)/B_i$. For fixed emission angles, the electron's spatial path remains unchanged as long as the ratios $B_i/\sqrt{K_i}$ and $E/K_i$ are held fixed, but the electron takes a different time to traverse it. This scaling law is consistent with the familiar scaling in electron optics: for a fixed magnetic-lens geometry, higher-energy electrons require a stronger magnetic field to produce the same deflection~\cite[Sec.~36.1]{hawkes_2018_vol2}.

\subsection{Paraxial motion}
\label{subsec:paraxial}

An electron emitted close to the axis at a small angle $\theta_i$ stays close to it, so we expand the equations of motion to leading order in its distance $\rho$ from the axis to obtain the \textit{paraxial equations of motion}, and from them the arrival angles $(\theta_f,\varphi_f)$ as functions of the emission angles $(\theta_i,\varphi_i)$ and the magnetic field at the sample, $B_i$, to leading order in $\theta_i$. This paraxial expansion was introduced by Busch for cathode rays in axially symmetric electric and magnetic fields~\cite{busch_1926,busch_1927}, and it founded the theory of the magnetic lenses used in electron microscopes. In magneto-ARPES, the photoelectrons are emitted from the sample inside the magnetic-field region and travel toward the analyzer, where the field is much weaker. Whereas a conventional electron lens images each object point onto an image point, here the quantity of interest is the angular mapping $(\theta_i,\varphi_i)\mapsto(\theta_f,\varphi_f)$ of Sec.~\ref{subsec:eom}. Inverting this mapping allows us to recover the emission directions---and hence the emission momenta---from the arrival directions measured by the analyzer.

In this subsection, we model the coil as an axially symmetric winding about the $z$ axis, carrying a purely azimuthal current density. The field of such a coil is axially symmetric and has no azimuthal component. We expand this field in powers of $\rho$ about the coil axis. In the flight region, smoothness and $\nabla\cdot\Bbf=0$ give
\begin{align}
B_z=\mathcal{B}(z)+O(\rho^2),\quad B_\rho=-\tfrac12\mathcal{B}'(z)\,\rho+O(\rho^3),
\label{eq:field_expansion}
\end{align}
where $\mathcal{B}(z)\equiv B_z(0,z)$ is the on-axis magnetic field and the prime denotes differentiation with respect to $z$.

We combine the transverse coordinates into the complex position $w=x+iy=\rho\,e^{i\phi}$, where $\phi$ is the azimuth of the position. The \emph{ray slope} of the trajectory is $w'(z)=(v_x+iv_y)/v_z=\tan\theta\,e^{i\varphi}$, where $\theta$ and $\varphi$ are the polar and azimuthal angles of the velocity. We describe the transverse motion by the position $u=e^{-i\chi}w$ in a frame that rotates about the axis by the angle
\begin{align}
\chi(z)\equiv-\int_{z_i}^{z}\frac{q\mathcal{B}(\tilde z)\,d\tilde z}{2\sqrt{2m\mathcal{K}(\tilde z)}},
\label{eq:orbit_chi}
\end{align}
where $\mathcal{K}(z)\equiv K_i\cos^2\theta_i+qE(z-z_i)$ is the kinetic energy of the axial motion and $K_i$ is the kinetic energy at emission. To leading order in $\rho$, $u$ obeys the paraxial orbit equation (see Appendix~\ref{app:paraxial_derivation} and Ref.~\cite{hawkes_2018_vol1}),
\begin{align}
u''(z)+\frac{\eta}{2}\frac{u'(z)}{1+\eta(z-z_i)}+\frac{\kappa^2}{4}\frac{b^2(z)\,u(z)}{1+\eta(z-z_i)}=O(\rho^3),
\label{eq:orbit_u}
\end{align}
where $\kappa\equiv\frac{qB_i}{\sqrt{2mK_i}\cos\theta_i}$, $\eta\equiv\frac{qE}{K_i\cos^2\theta_i}$ and $b(z)\equiv\mathcal{B}(z)/B_i$. In the rotating frame, the magnetic field in Eq.~\eqref{eq:orbit_u} pulls the electron towards the axis, independent of the sign of $q\mathcal{B}$.

We first neglect the size of the beam spot, so that every electron is emitted from the coil axis, at $w(z_i)=0$, with the ray slope $w'(z_i)=\tan\theta_i\,e^{i\varphi_i}$. This translates to the initial conditions $u(z_i)=0$ and $u'(z_i)=w'(z_i)$. Without its $O(\rho^3)$ remainder, Eq.~\eqref{eq:orbit_u} is linear and homogeneous in $u$ and has real coefficients, so that its solution is $u(z)=w'(z_i)\,R(z)$, where the \emph{unit axial ray} $R(z)$ is the real solution with $R(z_i)=0$ and $R'(z_i)=1$. The orbit in the laboratory frame, $w=e^{i\chi}u$, is thus
\begin{align}
w(z)=\tan\theta_i\,e^{i[\varphi_i+\chi(z)]}\,R(z).
\label{eq:orbit_scaling}
\end{align}
It is the unit axial ray $R(z)$ scaled by $\tan\theta_i$ and rotated by $\chi(z)$ from the emission azimuth $\varphi_i$. The emission angle enters Eq.~\eqref{eq:orbit_u} only through $\cos\theta_i$ in $\kappa$ and $\eta$, so that $R(z)$ is the same for all small emission angles up to corrections of order $\theta_i^2$.

The arrival ray slope at the analyzer is given by
\begin{align}
w'(z_f)&=e^{i\chi(z_f)}\,\mathcal{R}\,w'(z_i)+O(\theta_i^3),\nonumber\\
\mathcal{R}&\equiv R'(z_f)+i\chi'(z_f)\,R(z_f).
\label{eq:arrival_slope}
\end{align}
Since $w'(z_f)=\tan\theta_f\,e^{i\varphi_f}$, the arrival angles are
\begin{align}
\tan\theta_f&=\tan\theta_i\,\abs{\mathcal{R}}+O(\theta_i^3),
\label{eq:contraction_law}
\\
\varphi_f-\varphi_i&=\chi(z_f)+\arg\mathcal{R}+O(\theta_i^2).
\label{eq:rotation_law}
\end{align}
We call $\abs{\mathcal{R}}$ the \emph{contraction factor}. By Eq.~\eqref{eq:orbit_scaling}, the electron arrives on the radial line of azimuth $\varphi_i+\chi(z_f)$, and $\arg\mathcal{R}$ is the angle by which its transverse velocity is tilted out of this line. This tilt vanishes when the field at the analyzer is negligible.

\begin{figure}[t]
\centering
\includegraphics[width=\linewidth]{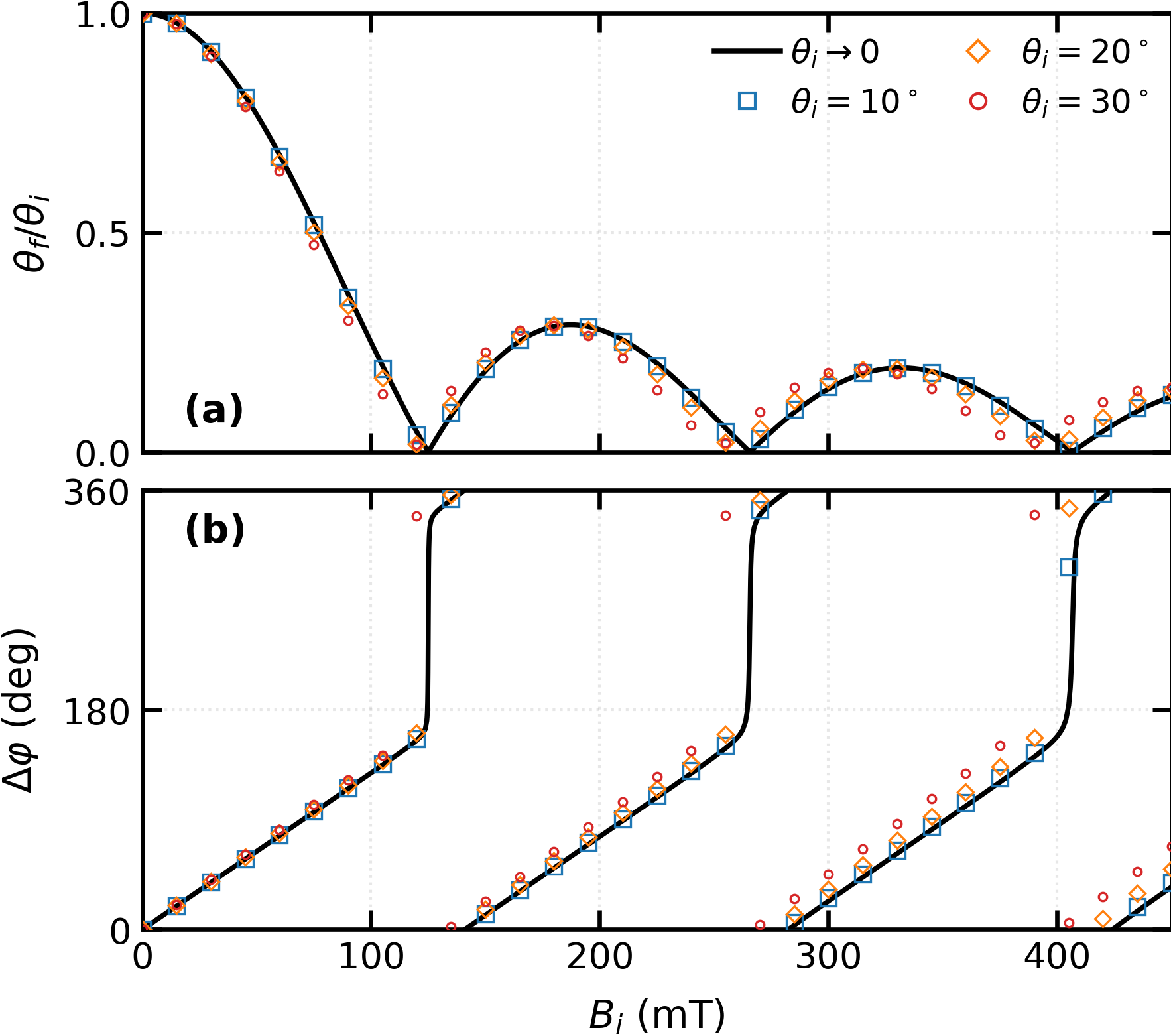}
\caption{\textbf{Paraxial contraction and rotation.}
(a) Polar contraction $\theta_f/\theta_i$ and (b) azimuthal rotation $\Delta\varphi = \varphi_f - \varphi_i$ versus the magnetic field at the sample, $B_i$, for an ideal point dipole at the origin without bias. The black curves are the paraxial limit calculated from Eqs.~(\ref{eq:contraction_law}, \ref{eq:rotation_law}), which only use the on-axis field. The symbols at $\theta_i\in\{10,20,30\}^\circ$ are obtained from full trajectory simulations, Eq.~\eqref{eq:eom}. Parameters: $K_i=100$\,eV, $z_i=3$\,mm, $z_f=38$\,mm.}
\label{fig:paraxial_laws}
\end{figure}

Figure~\ref{fig:paraxial_laws} verifies the paraxial laws, Eqs.~(\ref{eq:contraction_law}, \ref{eq:rotation_law}), against full trajectory simulations based on Eq.~\eqref{eq:eom}, for a point dipole field 
without bias at $K_i=100$\,eV, a kinetic energy reached in synchrotron ARPES. By the scaling law of Eq.~\eqref{eq:scaling_law}, the curves of Fig.~\ref{fig:paraxial_laws} hold at any other kinetic energy with $B_i$ scaled by $\sqrt{K_i/(100\,\mathrm{eV})}$. The deviations from the paraxial predictions at finite $\theta_i$ are analyzed in Appendix~\ref{app:paraxial_accuracy}.

\subsection{Angular lensing by a point dipole}
\label{subsec:dipole_lens}
For the idealized case of a point dipole field with no bias, the orbit equation~\eqref{eq:orbit_u} of Sec.~\ref{subsec:paraxial} has a closed-form solution, which displays the angular lensing as an explicit function of the magnetic field.

We consider a dipole at the origin, oriented along the $z$ axis, with the sample above it at $z_i>0$. The on-axis field of the dipole falls as $z^{-3}$, so that $b(z)=(z_i/z)^3$. With no bias, $\eta=0$, and Eq.~\eqref{eq:orbit_u} for the unit axial ray $R(z)$ becomes
\begin{align}
R''(z)+\frac{\kappa^2}{4}\,\frac{z_i^6}{z^6}\,R(z)=0.
\label{eq:dipole_orbit_equation}
\end{align}
For a power-law field such as $\mathcal{B}\propto z^{-3}$, the paraxial orbit equation is solved by Bessel functions~\cite{gianola_1952}, \cite[Sec.~36.3.3]{hawkes_2018_vol2}. We solve Eq.~\eqref{eq:dipole_orbit_equation} for $R$ in Appendix~\ref{app:dipole_exact}. Substituting $R$ into Eqs.~(\ref{eq:contraction_law}, \ref{eq:rotation_law}) and taking the limit $z_f\to\infty$, in which the field at the analyzer vanishes, we obtain the contraction and the rotation
\begin{align}
\begin{aligned}
\frac{\tan\theta_f}{\tan\theta_i}&=\Gamma(\tfrac54)\big(\tfrac{|\kappa| z_i}{8}\big)^{-1/4}\abs{\!J_{1/4}\!\big(\tfrac{|\kappa| z_i}{4}\big)},\\
\varphi_f - \varphi_i&=-\frac{\kappa z_i}{4}+\pi\,n,
\end{aligned}
\label{eq:dipole_angles}
\end{align}
where $J_{1/4}$ is the Bessel function of the first kind of order $1/4$, and $n=0$ if $J_{1/4}(|\kappa|z_i/4)>0$ and $n=1$ otherwise. The polar angle oscillates and decays with $B_i$ as a Bessel function, while the azimuthal angle is linear in $B_i$ and jumps by $180^\circ$ at each sign change of $R'(z_f\to\infty,B_i)$. The dipole field is thus an angular lens whose contraction is not monotonic in the field strength, see Fig.~\ref{fig:paraxial_laws}(a).

In the small-emission-angle limit, the contraction factor in Eq.~\eqref{eq:dipole_angles} becomes zero at the following critical fields:
\begin{align}
B_c^{(n)}=\frac{4\,j_{1/4,n}}{|q|\,z_i}\sqrt{2mK_i},
\label{eq:dipole_critical_fields}
\end{align}
where $j_{1/4,n}$ is the $n$-th zero of $J_{1/4}$. The critical fields scale as $\sqrt{K_i}$, as the scaling law of Eq.~\eqref{eq:scaling_law} requires. We call the condition $B_i=B_c^{(n)}$ an \emph{angular focus}: all small emission angles arrive in nearly the same direction, so that the angular information collapses. In the theory of magnetic electron lenses, Gianola and Hawkes found the same zeros of $J_{1/4}$ as the condition for an object-side focal point~\cite{gianola_1952,hawkes_2002}. For a general field profile and a finite flight length, we define the critical fields $B_c^{(n)}$ as the zeros of $R'(z_f)$ in the limit $\theta_i\to0$. The angular foci are a limiting factor for magneto-ARPES, since the analyzer measures only the direction of a photoelectron and not its arrival position. Between the angular foci, the arrival angles recover, so that the momentum information is preserved and can be reconstructed.

\begin{figure}[t]
\centering
\includegraphics[width=\linewidth]{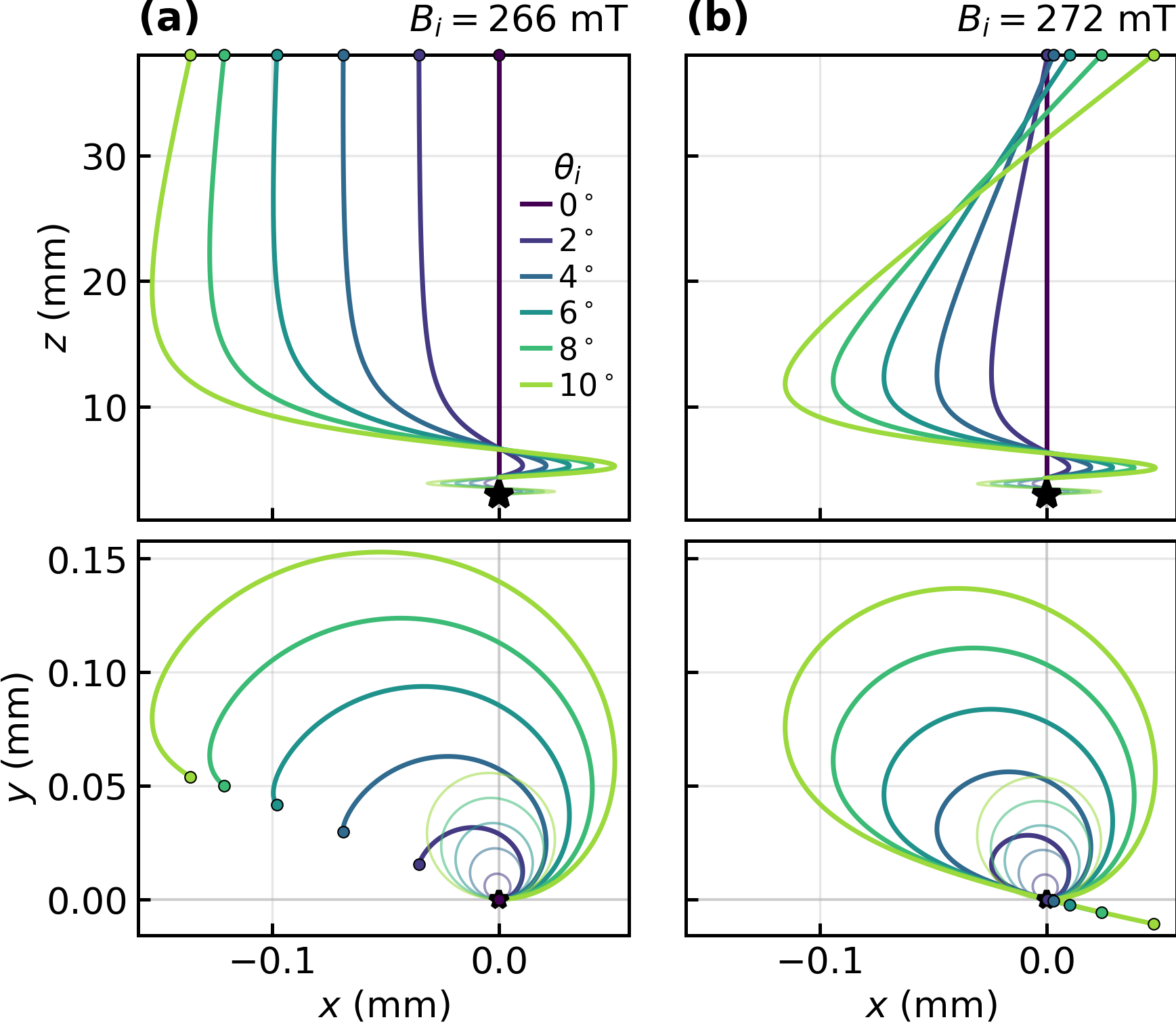}
\caption{\textbf{The foci in real and angular space.}
Numerical trajectories following Eq.~\eqref{eq:eom} in the field of a point dipole at the origin, in side view $x$--$z$ (upper panels) and in top view $x$--$y$ (lower panels). (a) The second \emph{angular} focus, $B_i=B_c^{(2)}$. (b) The second real-space focus. Thin faded lines mark the path up to the first axis crossing. Parameters: $K_i=100$\,eV, $\varphi_i=0$, $z_i=3$\,mm, $z_f=38$\,mm, no bias.}
\label{fig:foci_trajectories}
\end{figure}

The zeros of $R(z)$ define the real-space foci of the dipole lens, where all paraxial rays from the emission point return to the axis~\cite{gianola_1952}. The existence of such foci was proved by Busch for an axially symmetric magnetic field~\cite{busch_1926}. For $B_c^{(n)}<B_i<B_c^{(n+1)}$, the ray crosses the axis $n$ times on its way to $z=\infty$. Figure~\ref{fig:foci_trajectories} contrasts the two kinds of foci in full trajectory simulations. At the second angular focus, Fig.~\ref{fig:foci_trajectories}(a), the arrival directions are nearly parallel while the arrival positions spread. At the second real-space focus, Fig.~\ref{fig:foci_trajectories}(b), where $R(z_f)=0$, the paraxial theory predicts that the arrival positions coincide while the arrival directions remain distinct. The full trajectory simulations show a residual spread in arrival positions that increases with emission angle. The flight length of Figs.~\ref{fig:paraxial_laws} and~\ref{fig:foci_trajectories} is finite, so that the field at the analyzer has a nonzero value, $4.9\times10^{-4}B_i$. Appendix~\ref{app:dipole_exact} compares this case with the limit $z_f\to\infty$ of Eq.~\eqref{eq:dipole_angles}.

Magneto-ARPES measurements are therefore best made at fields away from the critical fields $B_c^{(n)}$. When the field of interest lies near one of them, a change of the kinetic energy moves the angular foci: by the scaling law of Eq.~\eqref{eq:scaling_law}, every critical field without bias scales as $\sqrt{K_i}$. Since the photon energy sets $K_i$, a tunable photon energy, as at a synchrotron, shifts the angular foci. At a fixed photon energy, an applied bias voltage can also move the angular foci (Sec.~\ref{subsec:coil_design}).

\section{Momentum reconstruction}
\label{sec:reconstruction}
While Sec.~\ref{sec:theory} shows how to compute the arrival angles $(\theta_f,\varphi_f)$ from the emission angles $(\theta_i,\varphi_i)$ for given $B_i$, $K_i$ and $V_\mathrm{bias}$, an ARPES measurement needs the inverse mapping: the emission angles have to be determined from the measured arrival angles. In this section, we present a computational protocol that solves this inverse problem.

Unless stated otherwise, we demonstrate the protocol using the following parameters that correspond to the laser-based magneto-ARPES setup presented in Ref.~\cite{obando_2026}. The general scaling relations in Eq.~\eqref{eq:scaling_law} allow us to project the results to synchrotron ARPES with higher photon energies as well as setups with larger magnetic fields. We model a multilayer solenoid of inner radius $R_\mathrm{in}=3.17$\,mm, outer radius $R_\mathrm{out}=6.80$\,mm and height $H=7.2$\,mm, wound with $N=640$ turns. We place the origin of the axial coordinate at its top face. The sample sits on the coil axis inside the bore, $0.5$\,mm below the top face ($z_i=-0.5$\,mm), and the analyzer entrance lies a flight length $L\equiv z_f-z_i=35$\,mm away. The maximum current through the coil limits the field at the sample to $B_i\lesssim30$\,mT. The photoelectrons are emitted with kinetic energy $K_i=2$\,eV. The bias voltage can be tuned from $0$ to $V_\mathrm{bias}=-80$\,V, corresponding to the bias field $E=V_\mathrm{bias}/L$ running from $0$ to $-2.29$\,kV/m.

\subsection{Reconstruction protocol}
\label{subsec:reconstruction_protocol}

\begin{figure}[t]
\centering
\begin{tikzpicture}[
    font=\footnotesize,
    node distance=4mm,
    data/.style={rectangle, rounded corners=2.5pt, draw=NavyBlue!75!black, semithick,
                 fill=NavyBlue!10, text width=62mm, align=flush center,
                 inner sep=3pt, minimum height=7mm},
    op/.style={rectangle, draw=BurntOrange!85!black, semithick,
               fill=BurntOrange!15, text width=62mm, align=flush center,
               inner sep=3pt, minimum height=7mm},
    arr/.style={-{Latex[length=1.6mm,width=1.3mm]}, semithick, draw=black!75},
    head/.style={font=\footnotesize\bfseries}
]
\node[data] (field) {Field map $\Bbf(\rbf)$ $+$ bias $V_\mathrm{bias}$};
\node[op,   below=of field] (sim)    {Forward trajectory simulation over\\ $\{\theta_i,B_i,K_i\}$ at $\varphi_i=0$};
\node[data, below=of sim]   (tables) {Deflection data $\theta_f(\theta_i,B_i,K_i)$, $\Delta\varphi(\theta_i,B_i,K_i)$};
\node[data, below=10mm of tables] (in) {Measured intensity $I_f(K_f,\theta_f,\varphi_f)$\\ at field $B_i$, bias $V_\mathrm{bias}$};
\node[op,   below=of in]  (inv) {Interpolate to $(B_i,K_i)$, invert $\theta_f\!\to\!\theta_i$,\\ reassign $\varphi_i=\varphi_f-\Delta\varphi$, $K_i=K_f-qV_\mathrm{bias}$};
\node[data, below=of inv] (out) {Reconstructed intensity\\ $I_i(K_i,\theta_i,\varphi_i)$};
\node[head, above=1.5mm of field] {Calibration stage (per instrument)};
\node[head, above=1.5mm of in]    {Reconstruction stage (per measured image)};
\draw[arr] (field) -- (sim);
\draw[arr] (sim) -- (tables);
\draw[arr] (in) -- (inv);
\draw[arr] (inv) -- (out);
\draw[arr] (tables.west) -- ++(-5mm,0) |- (inv.west);
\end{tikzpicture}
\caption{\textbf{Reconstruction protocol.}
The calibration stage (top) is run once for a given instrument, the reconstruction stage (bottom) once per measured image.}
\label{fig:reconstruction_flowchart}
\end{figure}
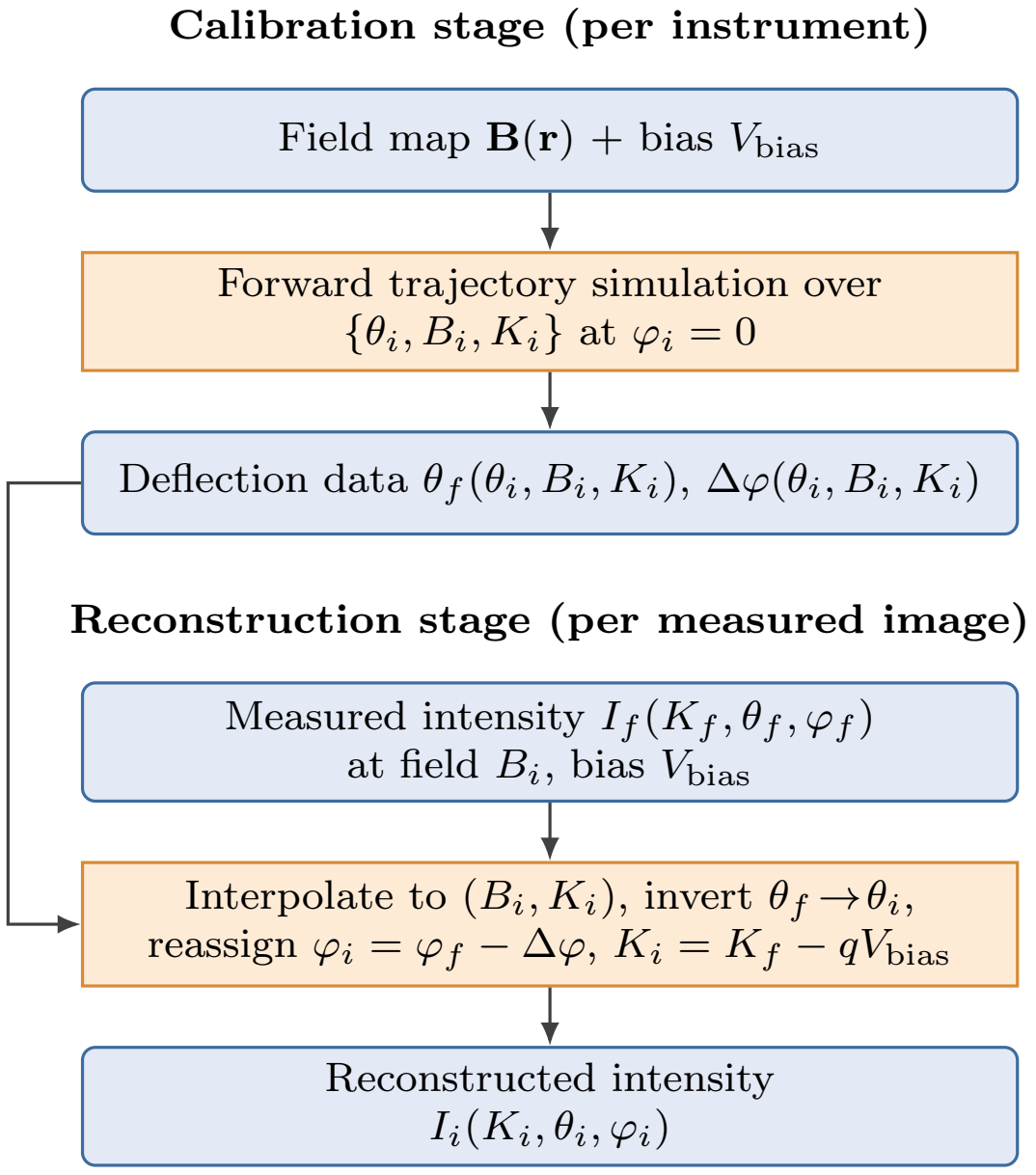

The reconstruction protocol is split into two stages, shown in Fig.~\ref{fig:reconstruction_flowchart}. In the \textit{calibration stage}, run once for a given instrument, we choose a grid of emission angles $\theta_i$, fields at the sample $B_i$ and kinetic energies $K_i$, and run one forward trajectory simulation of Eq.~\eqref{eq:eom} for every grid point $(\theta_i,B_i,K_i)$. The arrival directions of these trajectories tabulate the contraction and rotation of the momentum image
\begin{align}
  \theta_f(\theta_i,B_i,K_i), \quad 
  \Delta\varphi(\theta_i,B_i,K_i),
  \label{eq:calibration_table}
\end{align}
where $\Delta\varphi\equiv\varphi_f-\varphi_i$. The axial symmetry allows us to consider only the case $\varphi_i=0$. We solve the equations of motion~\eqref{eq:eom} with the Dormand--Prince Runge--Kutta method of order 5(4)~\cite{dormand_1980} at a relative tolerance of $10^{-5}$ or tighter. The magnetic field $\Bbf(\rbf)$ at an arbitrary location can be obtained by bilinear interpolation from a pre-computed grid in the $(\rho,z)$ plane, which can be calculated with a finite-element solver or an analytic winding model; for the coil of this paper, we compute it with Magpylib~\cite{magpylib} from the winding specified above. The bias creates a uniform axial field of strength $E=V_\mathrm{bias}/L$. Every trajectory is launched from the coil axis and the integration stops at the analyzer plane $z=z_f$, where the arrival direction $(\theta_f,\varphi_f)$ is read off from the final velocity.

In the \textit{reconstruction stage}, run once per measured image, the data of Eq.~\eqref{eq:calibration_table} are interpolated to the field $B_i$ at the sample during the measurement, and to the emission kinetic energy $K_i=K_f-qV_\mathrm{bias}$. This gives $\theta_f(\theta_i;B_i,K_i)$ and $\Delta\varphi(\theta_i;B_i,K_i)$ as functions of $\theta_i$ alone. Then the measured angles are inverted to find the emission angles
\begin{align}
  \theta_i &= \theta_f^{-1}(\theta_f;B_i,K_i),
  \label{eq:angle_inversion}
  \\
  \varphi_i &= \varphi_f - \Delta\varphi(\theta_i;B_i,K_i).
  \label{eq:angle_inversion2}
\end{align}
This assumes the invertibility of the function $\theta_f(\theta_i;B_i,K_i)$, which will be addressed in Sec.~\ref{subsec:shifting_foci}.

The measured intensity $I_f(K_f,\theta_f,\varphi_f)$ and the reconstructed intensity $I_i(K_i,\theta_i,\varphi_i)$ give the photoelectron densities per unit kinetic energy and solid angle at the analyzer and at emission, respectively. Conservation of particle number requires
\begin{equation}
I_i\,\mathrm{d}K_i\,\mathrm{d}\Omega_i
=I_f\,\mathrm{d}K_f\,\mathrm{d}\Omega_f,
\label{eq:photoelectron_number_conservation}
\end{equation}
where $\mathrm{d}\Omega=\sin\theta\,\mathrm{d}\theta\,\mathrm{d}\varphi$ is the solid-angle element. At fixed bias, $K_f=K_i+qV_\mathrm{bias}$, so that $\mathrm{d}K_f=\mathrm{d}K_i$. At fixed magnetic field and emission energy, Eqs.~\eqref{eq:angle_inversion} and~\eqref{eq:angle_inversion2} give $\mathrm{d}\theta_f\,\mathrm{d}\varphi_f=\abs{\partial\theta_f/\partial\theta_i}\,\mathrm{d}\theta_i\,\mathrm{d}\varphi_i$, and therefore
\begin{align}
I_i(K_i,\theta_i,\varphi_i)
=I_f(K_f,\theta_f,\varphi_f)\,\frac{\sin\theta_f}{\sin\theta_i}
\abs{\frac{\partial\theta_f}{\partial\theta_i}}.
\label{eq:intensity_transform}
\end{align}

The reconstructed intensity is the ordinary ARPES intensity that the analyzer would record without the field, proportional to the spectral function $A(\kbf,\omega)$ weighted by the squared photoemission matrix element and the Fermi function within the usual photoemission approximations~\cite{Damascelli_2004}.

\subsection{Invertibility}
\label{subsec:shifting_foci}
\begin{figure}[t]
\centering
\includegraphics[width=\linewidth]{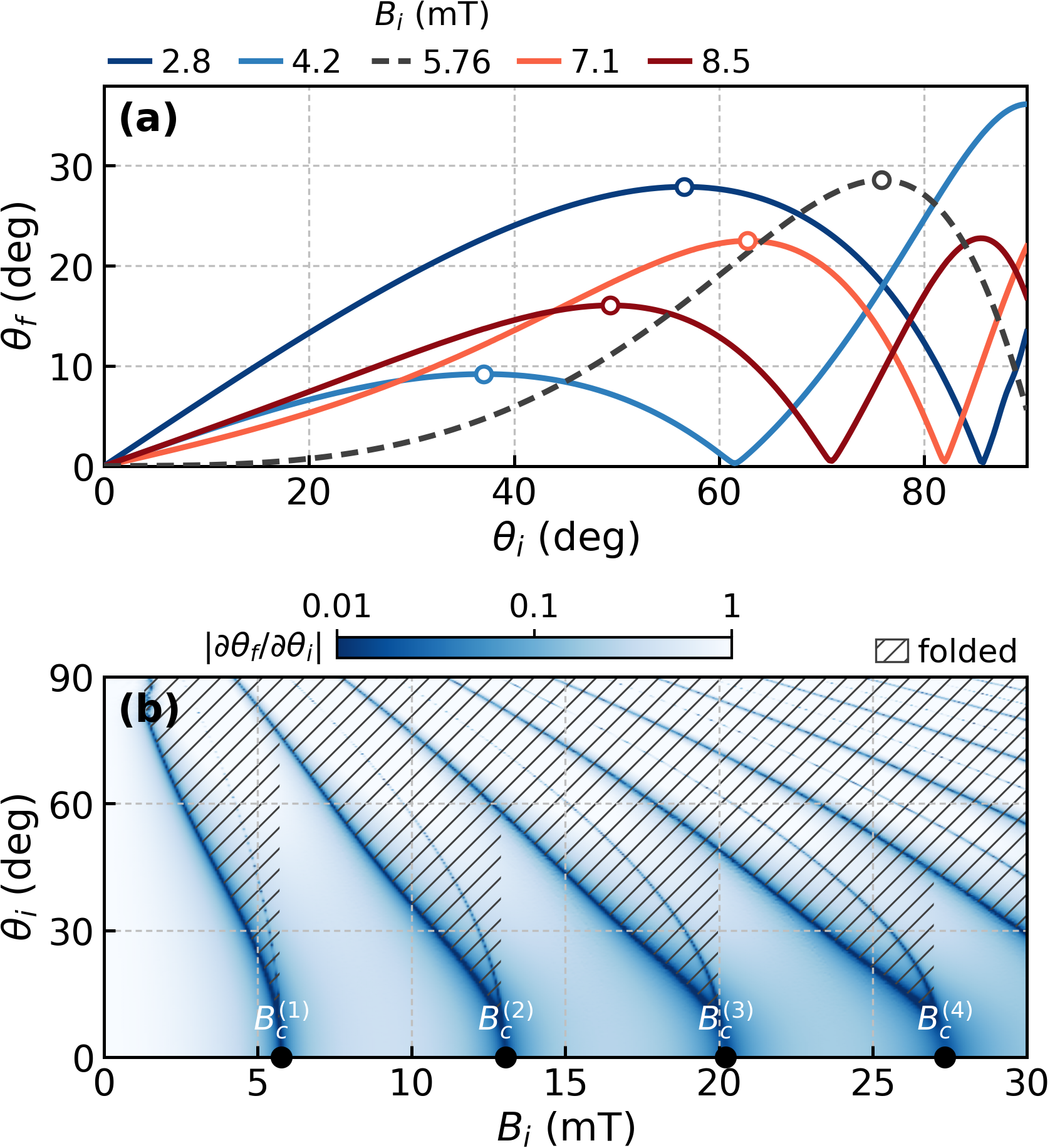}
\caption{
\textbf{Invertibility of the angular lensing.} 
(a) Simulated measured angle $\theta_f$ versus emission angle $\theta_i$, at fields $B_i$ around $B_c^{(1)}=5.76$\,mT. Open circles: the fold angle $\theta_i^\ast$ at which $\partial\theta_f/\partial\theta_i=0$. (b) Mapping derivative $\abs{\partial\theta_f/\partial\theta_i}$ of $\theta_f(\theta_i)$ in the $(B_i,\theta_i)$ plane. Hatched: the folded region $\theta_i>\theta_i^\ast(B_i)$, where the mapping is no longer monotonic. The folded region does not reach $\theta_i=0$ because of the nonzero residual field $\mathcal{B}(z_f)$ at the analyzer. Parameters: $K_i=2$\,eV, no bias.
}
\label{fig:invertibility}
\end{figure}

The reconstruction protocol has to invert the mapping $\theta_f(\theta_i)$ of Eq.~\eqref{eq:angle_inversion}, since the analyzer measures only the arrival direction but not the arrival position (Sec.~\ref{subsec:eom}). This mapping is invertible only where it is monotonic, so the inversion fails beyond the fold angle $\theta_i^\ast$ at which $\partial\theta_f/\partial\theta_i=0$. We locate the fold angles in Fig.~\ref{fig:invertibility}, for the coil specified in Sec.~\ref{sec:reconstruction}.

Figure~\ref{fig:invertibility}(a) plots the measured angle $\theta_f$ against the emission angle $\theta_i$ from normal to grazing emission, at fields $B_i$ below, at and above the first critical field of the coil. Every curve rises to a maximum, marked by an open circle, and then folds back at large $\theta_i$.
The electrons emitted at large angles therefore arrive near the center of the image, on top of the emission at small angles, and an analyzer that only collects the angular information cannot separate the two. Unless all of the spectral weight at the kinetic energy of interest already lies at small emission angles, as for a single pocket around normal emission, the range of emission angles therefore has to be limited at the sample, for example by an aperture.

Figure~\ref{fig:invertibility}(b) shows the mapping derivative $\abs{\partial\theta_f/\partial\theta_i}$ in the $(B_i,\theta_i)$ plane and hatches the \textit{folded} region $\theta_i>\theta_i^\ast(B_i)$, whose lower boundary is the fold angle $\theta_i^\ast(B_i)$ marked by the open circles in Fig.~\ref{fig:invertibility}(a). We call the rest of the plane the \textit{one-to-one} region. A measurement at a specific field $B_i$ can be inverted if the emission angles $\theta_i$ are restricted to the \textit{one-to-one} region. Magneto-ARPES measurements can therefore be reconstructed over a large range of emission angles and magnetic fields, even beyond the critical fields. Within the one-to-one region, the mapping derivative sets the angular resolution: an analyzer resolution $\Delta\theta_f$ corresponds to the emission-angle resolution $\Delta\theta_i=\Delta\theta_f/\abs{\partial\theta_f/\partial\theta_i}$. The mapping derivative is close to 1 at weak fields and vanishes on the boundary $\theta_i=\theta_i^\ast(B_i)$. Between $B_c^{(1)}$ and $B_c^{(2)}$, it stays below $0.4$ for $\theta_i\le20^\circ$, so that the emission-angle resolution $\Delta\theta_i$ is coarser than the analyzer resolution $\Delta\theta_f$ by at least a factor of $2.5$.

Figure~\ref{fig:invertibility} is calculated at $K_i=2$\,eV without bias. By the scaling law of Eq.~\eqref{eq:scaling_law}, it also holds at any other kinetic energy $K_i$, with the field axis $B_i$ scaled by $\sqrt{K_i/(2\,\mathrm{eV})}$. The critical fields therefore rise as $\sqrt{K_i}$: the first critical field $B_c^{(1)}$ equals $5.76$\,mT and $40.7$\,mT at $K_i=2$\,eV and $100$\,eV, respectively. Under this rescaling of $B_i$, the one-to-one region of Fig.~\ref{fig:invertibility}(b) spans the same emission angles, but the in-plane momentum $\hbar k_\parallel=\sqrt{2mK_i}\sin\theta_i$ of a given angle grows as $\sqrt{K_i}$. For example, grazing emission, $\theta_i=90^\circ$, corresponds to $k_\parallel=0.72\,\text{\AA}^{-1}$ and $5.12\,\text{\AA}^{-1}$ at $K_i=2$\,eV and $100$\,eV, respectively.

\subsection{Broadening from a finite \texorpdfstring{beam}{beam} spot}
\label{subsec:spot}
So far, we have assumed that every photoelectron leaves the sample on the coil axis (Sec.~\ref{subsec:paraxial}). In practice, the photon beam illuminates a spot of finite area on the sample, which broadens the ARPES spectrum measured in the magnetic field. The deflection by the field depends on where the electron leaves the sample, so that electrons emitted in the same direction from different points of the spot arrive at different angles. We derive this broadening from the paraxial orbit equation~\eqref{eq:orbit_u} and test the reconstruction protocol of Sec.~\ref{subsec:reconstruction_protocol} on a spectrum broadened by the spot.

An electron emitted at the point $w_0$ of the sample plane, at the distance $\rho_0=\abs{w_0}$ from the axis, with the ray slope $w'(z_i)$, starts in the rotating frame with $u(z_i)=w_0$ and $u'(z_i)=w'(z_i)-i\chi'(z_i)\,w_0$. Without its $O(\rho^3)$ remainder, Eq.~\eqref{eq:orbit_u} is linear, so that its solution is
\begin{align}
u(z)=w_0\,S(z)+\big[w'(z_i)-i\chi'(z_i)\,w_0\big]R(z),
\label{eq:offaxis_solution}
\end{align}
where $R(z)$ is the unit axial ray of Eq.~\eqref{eq:orbit_scaling} and the \emph{unit parallel ray} $S(z)$ is the real solution with $S(z_i)=1$ and $S'(z_i)=0$. Differentiating $w=e^{i\chi}u$ at the analyzer gives the arrival ray slope
\begin{align}
w'(z_f)&=e^{i\chi(z_f)}\big[\mathcal{R}\,w'(z_i)+\beta\,w_0\big]+O(\theta_i^3,\rho_0^3),\nonumber\\
\beta&=S'(z_f)+i\chi'(z_f)\,S(z_f)-i\chi'(z_i)\,\mathcal{R},
\label{eq:offaxis_slope}
\end{align}
where $\mathcal{R}$ is the factor of Eq.~\eqref{eq:arrival_slope}.

To first order in $\theta_i$ and $\rho_0$, an off-axis emission at $w_0$ shifts the whole image by $e^{i\chi(z_f)}\beta w_0$, independent of the emission direction. Assuming every point of the spot emits the same spectrum, the recorded intensity is therefore the convolution
\begin{align}
I_f^\mathrm{spot}(w')&=\int\mathrm{d}^2w_0\,p(w_0)\,I_f\big(w'-e^{i\chi(z_f)}\beta\,w_0\big)\nonumber\\
&=\int\mathrm{d}^2\zeta\,\frac{1}{\abs{\beta}^2}\,p\Big(\frac{e^{-i\chi(z_f)}\,\zeta}{\beta}\Big)\,I_f(w'-\zeta),
\label{eq:spot_convolution}
\end{align}
where $I_f(w')$ is the measured intensity of Eq.~\eqref{eq:photoelectron_number_conservation} for a source on the axis, written as a function of the arrival ray slope $w'=w'(z_f)$, and $p(w_0)$ is the beam spot intensity profile, normalized to unit integral over the sample plane. The spot thus smears every feature of the intensity into a copy of the spot profile, rotated by $\chi(z_f)+\arg\beta$ and with its widths multiplied by $\abs{\beta}$, so a circular spot of width $d$ broadens the arrival ray slope $w'$ by the width $\abs{\beta}d$. We therefore call $\beta$ the \emph{spot coefficient}. At small arrival angles, the transverse arrival momentum is $k\,w'$, with $k=\sqrt{2mK_i}/\hbar$, so the spot broadens it by the width $\abs{\beta}kd$.

\begin{figure}[t]
\centering
\includegraphics[width=\linewidth]{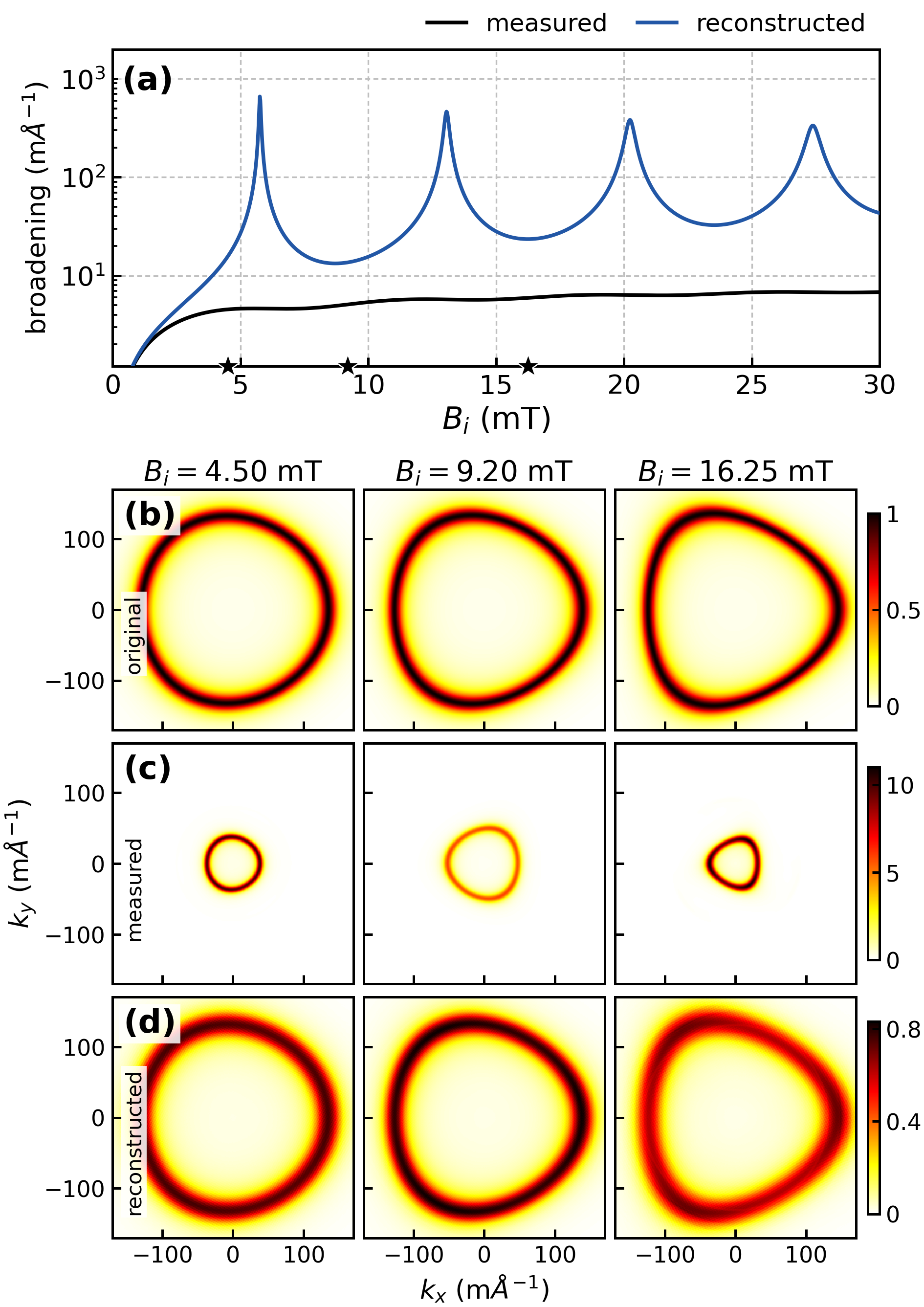}
\caption{\textbf{Broadening from a finite beam spot.}
(a) First-order broadening versus $B_i$ for a beam spot of width $d=20\,\mu$m: the measured broadening $\abs{\beta}kd$ of the arrival momenta, with the spot coefficient $\beta$ of Eq.~\eqref{eq:offaxis_slope} (black line), and the reconstructed broadening $\abs{\beta}kd/\abs{\mathcal{R}}$ of the emission momenta (blue line). (b--d) Model spectrum of Appendix~\ref{app:model} at the fields marked by stars in (a): (b) original intensity, whose contour changes with the field by construction, (c) measured intensity with a Gaussian beam spot of width $d$, in arrival momentum, and (d) its reconstruction, all in the same intensity unit. Parameters: $K_i=2$\,eV, no bias.}
\label{fig:spot_blur}
\end{figure}

Figure~\ref{fig:spot_blur}(a) plots the first-order measured broadening $\abs{\beta}kd$ of the arrival momenta for the coil specified in Sec.~\ref{sec:reconstruction}. We model the spot by a circular Gaussian of full width at half maximum $d=20\,\mu$m. Figure~\ref{fig:spot_blur}(a) also plots the reconstructed broadening $\abs{\beta}kd/\abs{\mathcal{R}}$ of the emission momenta, the measured broadening divided by the contraction factor $\abs{\mathcal{R}}$ of Eq.~\eqref{eq:contraction_law}. By the scaling law of Eq.~\eqref{eq:scaling_law}, $\abs{\beta}$ and $\abs{\mathcal{R}}$ keep their values at any other kinetic energy without bias if $B_i$ is scaled by $\sqrt{K_i/(2\,\mathrm{eV})}$, so that both broadenings in Fig.~\ref{fig:spot_blur}(a) grow in proportion to $k$, that is, as $\sqrt{K_i}$. Full trajectory simulations show that the measured broadening stays within $9\%$ of $\abs{\beta}kd$ up to $\theta_i=30^\circ$, while the reconstructed broadening of the emission momenta grows as the mapping derivative of Fig.~\ref{fig:invertibility}(b) falls and diverges at the fold angle (Fig.~\ref{fig:spot_map} in Appendix~\ref{app:off_axis}).

Figure~\ref{fig:spot_blur}(b--d) validates the reconstruction on a model spectrum that changes with the field (Appendix~\ref{app:model}). The measured images in Fig.~\ref{fig:spot_blur}(c) are computed from full trajectory simulations for every point of the spot (Appendix~\ref{app:model}). They are contracted and rotated with respect to the original images in Fig.~\ref{fig:spot_blur}(b), and the reconstruction in Fig.~\ref{fig:spot_blur}(d) returns them to the size and orientation of the original images. Averaged over direction, the radial maximum of the reconstructed intensity lies within $1\,\text{m\AA}^{-1}$ of the constant-energy contour of the model at all three fields, less than $1\%$ of the contour radius and much smaller than the contour's full width at half maximum of about $20\,\text{m\AA}^{-1}$ (Appendix~\ref{app:model}). At the three fields, the measured broadening $\abs{\beta}kd$ of the arrival momenta in Fig.~\ref{fig:spot_blur}(c) is $4.5$, $5.1$ and $5.9\,\text{m\AA}^{-1}$. Since the reconstruction divides the width of every feature of the measured intensity by the contraction factor, the reconstructed broadening left in Fig.~\ref{fig:spot_blur}(d) is, to first order in the spot size, $\abs{\beta}kd/\abs{\mathcal{R}}$, the blue line in Fig.~\ref{fig:spot_blur}(a). This broadening is $15.6$, $13.6$ and $23.5\,\text{m\AA}^{-1}$ at the three fields for normal emission. The reconstruction thus removes the contraction and the rotation of the measured image, but not the spot broadening.

\subsection{Designing the magnetic and electric fields}
\label{subsec:coil_design}

A magnetic coil with a higher critical field $B_c^{(1)}$ offers a wider range of fields for measurement. Such a coil also moves to higher fields the first peak of the reconstructed broadening in Fig.~\ref{fig:spot_blur}(a), which sits at $B_c^{(1)}$. The coil enters Eq.~\eqref{eq:orbit_u} only through the normalized profile $b(z)=\mathcal{B}(z)/B_i$, so the shape of $b(z)$ alone decides how high $B_c^{(1)}$ lies. Without bias, $\eta=0$, and Eq.~\eqref{eq:orbit_u} for $R(z)$ reduces to $R''=-\frac{\kappa^2}{4}\,b^2(z)R$, with $\kappa=qB_i/\sqrt{2mK_i}$ at $\theta_i\to0$. Integrating it from $z_i$ to $z_f$ with $R'(z_i)=1$ gives
\begin{align}
R'(z_f)=1-\frac{\kappa^2}{4}\int_{z_i}^{z_f}b^2(z)\,R(z)\,dz.
\label{eq:Rprime_integral}
\end{align}

For $B_i\le B_c^{(1)}$, the unit axial ray does not cross the axis, $R(z)>0$. While $R>0$, $R'$ falls along the path, so that, as $B_i$ grows from zero, $R(z_f)$ cannot reach zero before $R'(z_f)$ does. The field then only bends the ray toward the axis, Eq.~\eqref{eq:orbit_u}, so that it stays below the field-free one, $R(z)<z-z_i$. Substituting this inequality into Eq.~\eqref{eq:Rprime_integral} gives $R'(z_f)>1-\frac{\kappa^2}{4}M_1$, where
\begin{align}
M_1\equiv\int_{z_i}^{z_f}b^2(z)\,(z-z_i)\,dz
\label{eq:M1}
\end{align}
is the first moment of $b^2(z)$ about the sample. At $B_i=B_c^{(1)}$, $R'(z_f)=0$, so that
\begin{align}
B_c^{(1)}>\sqrt{\frac{8mK_i}{q^2M_1}}.
\label{eq:Bc1_moment}
\end{align}
While the design of the field depends on the engineering constraints of each instrument, Eq.~\eqref{eq:Bc1_moment} gives a simple guiding principle: the first angular focus is raised by reducing $M_1$, that is, by confining the field close to the sample, where the orbit is still near the axis. The bound of Eq.~\eqref{eq:Bc1_moment} also indicates that a field confined to within micrometers of the surface has its angular foci far above the field strengths it produces, consistent with the small rotation and contraction reported in Ref.~\cite{Li_2025}.

\begin{figure}[t]
\centering
\includegraphics[width=\linewidth]{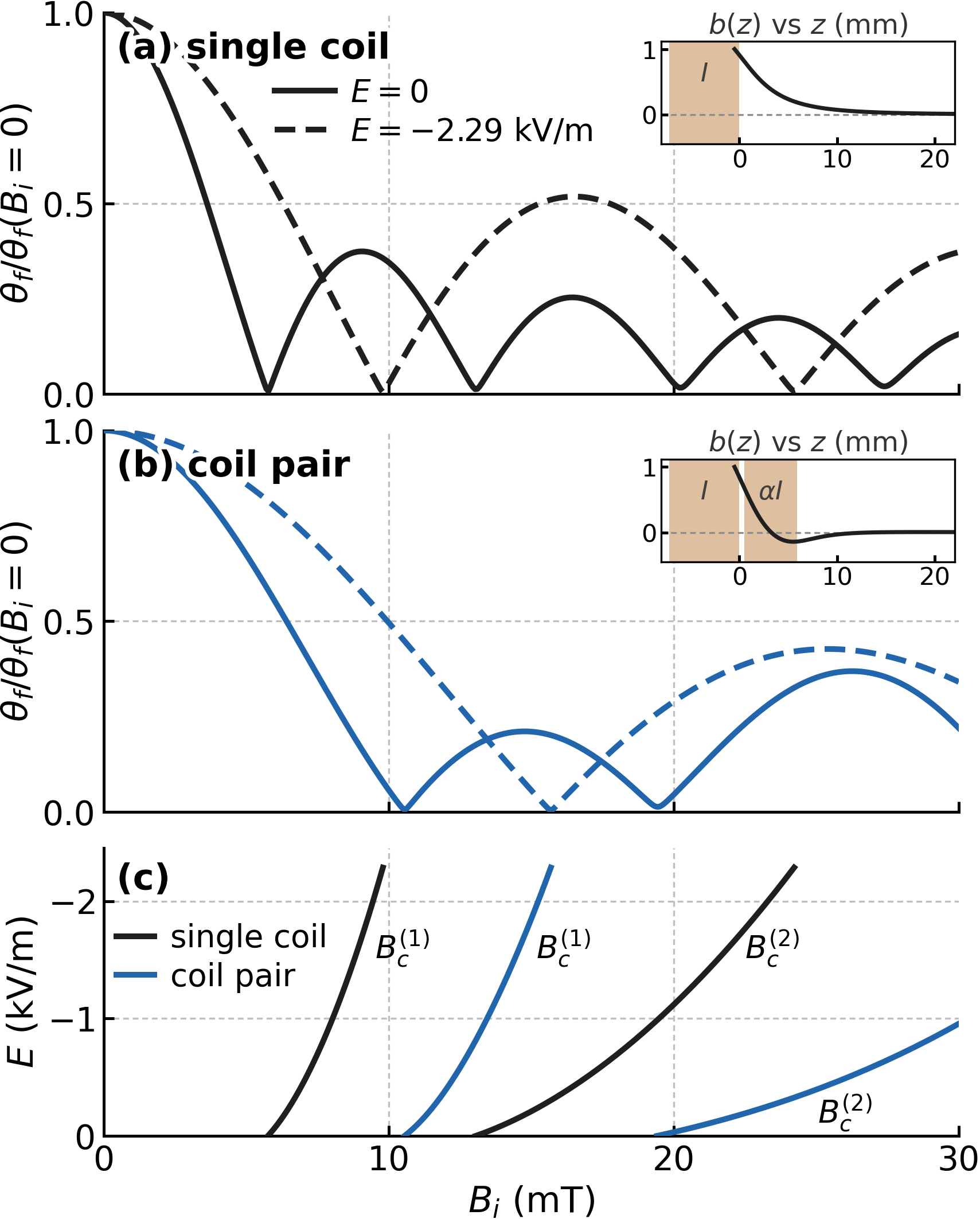}
\caption{\textbf{Designing magnetic and electric fields.}
(a,b) Normalized contraction $\theta_f/\theta_f(B_i=0)$ versus $B_i$ for the single coil (a, black) and the coil pair of Sec.~\ref{subsec:coil_design} (b, blue), without bias (solid) and at the bias field $E=-2.29$\,kV/m (dashed); insets, the on-axis profile $b(z)$ with the coils drawn as copper bands. In (b), the second coil has height $H_2=5.4$\,mm and $N_2=480$ turns, sits $0.5$\,mm above the primary, and carries the current $\alpha I$ with $\alpha=-0.36$. (c) The first two critical fields $B_c^{(1)}$ and $B_c^{(2)}$ of both coils, on the $B_i$ axis of (a,b), versus the bias field $E$.
All curves are paraxial, $\theta_i\to0$, from Eqs.~(\ref{eq:orbit_u}, \ref{eq:contraction_law}). Parameters: $K_i=2$\,eV.}
\label{fig:field_design}
\end{figure}

As a demonstration, we add a second coil coaxially above the primary one and compare the pair in Fig.~\ref{fig:field_design}(b) with the primary alone in Fig.~\ref{fig:field_design}(a). The second coil is wound on the same former with the same wire density but is shorter, and it carries a reversed current compared to the primary. Because the second coil sits above the sample, its reversed field cancels the primary's field mainly a few millimeters down the flight path, where the orbit is already far from the axis, so that the weight of $b^2$ in Eq.~\eqref{eq:M1} is large. The moment $M_1$ therefore drops by a factor of $3.1$, hence the bound of Eq.~\eqref{eq:Bc1_moment} rises by a factor of $1.75$. The first dip of the contraction at $E=0$ moves up by a similar factor, $1.83$, from Fig.~\ref{fig:field_design}(a) to Fig.~\ref{fig:field_design}(b). The price of the pair is a weaker field: because the second coil carries a reversed current, the pair produces only $77\%$ of the single coil's field at the sample for the same current in the primary, which lowers the largest reachable $B_i$ in the same proportion.

At a fixed photon energy, a bias voltage can also move the critical fields at which the angular foci occur. The bias does not enter the equation of motion~\eqref{eq:paraxial_rotating} in the rotating frame, only the axial velocity $\dot z$ of Eq.~\eqref{eq:axial_velocity}, which grows along the flight path for $qE>0$. The electron then spends less time in the strong field near the sample, and a larger $B_i$ is needed to bring $R'(z_f)$ to zero. Figure~\ref{fig:field_design}(c) follows the first two critical fields of the single coil against the bias field $E$. Both rise monotonically with $\abs{E}$. The bias, however, compresses every emission angle toward the axis, so that a fixed angular resolution of the analyzer gives a coarser resolution of the emission angles, and hence of the momenta. At $B_i=0$, the axial bias field conserves the transverse velocity $\abs{\vbf}\sin\theta$, while the kinetic energy grows from $K_i$ to $K_f=K_i+qV_\mathrm{bias}$, so that
\begin{align}
\sin\theta_f(B_i=0)=\sqrt{\frac{K_i}{K_f}}\,\sin\theta_i.
\label{eq:bias_compression}
\end{align}
The lower panels of Fig.~\ref{fig:absolute_arrival_angles} show the absolute arrival angles at a finite bias. A sample bias is already used in laser-based ARPES, where it accelerates the photoelectrons toward the analyzer to enlarge the collected momentum range~\cite{Gauthier_2021,Miao_2026,Gauthier_2026}. Varying this bias shifts the critical fields and allows measurements at any field up to the coil limit.

Figure~\ref{fig:field_design}(c) shows that the pair raises both critical fields at every bias. Without bias, its $B_c^{(1)}=10.56$\,mT already exceeds the $B_c^{(1)}=9.80$\,mT of the single coil at $E=-2.29$\,kV/m, without the compression of all emission angles that the bias causes, Eq.~\eqref{eq:bias_compression}. Appendix~\ref{app:absolute_arrival_angles} gives the arrival angles $\theta_f$ of both configurations at finite emission angles from full trajectory simulations.

\section{Conclusion and outlook}
\label{sec:conclusion}

We have combined analytical theory and numerical trajectory calculations to describe angular lensing in magneto-ARPES and developed a reconstruction protocol for magnetic-field-dependent spectra. Using the on-axis magnetic-field profile, the theory gives the contraction and rotation of the momentum image, identifies the angular foci, and quantifies the broadening from a finite beam spot. Momentum reconstruction remains possible beyond the first angular focus, provided that the contributing emission angles lie within the one-to-one region of the angular mapping. By undoing the angular contraction, however, the reconstruction coarsens the emission-angle resolution and enlarges the broadening from a finite beam spot. We have shown how a bias voltage shifts the angular foci away from the fields of interest and derived a criterion for designing magnetic-field configurations that move the foci to higher fields. The scaling law makes these results applicable to both laser-based and higher-energy synchrotron ARPES.

The paraxial theory of Sec.~\ref{subsec:paraxial} relies on the axial symmetry of the coil field, which reduces the transverse motion to the single orbit equation~\eqref{eq:orbit_u} in the frame rotating at the Larmor frequency, but a general magneto-ARPES setup may apply a field without this symmetry, such as an in-plane field~\cite{ryu_2023} or the stray field of a nanomagnet array~\cite{Li_2025}. For such fields, the protocol can extend its calibration grid of Sec.~\ref{subsec:reconstruction_protocol} to the emission azimuth $\varphi_i$, which the axial symmetry allowed us to drop. The scaling law of Sec.~\ref{subsec:eom} follows from the time rescaling alone and therefore holds for any static magnetic and electric fields.

\begin{acknowledgments}
H.T.L.\ recognizes the Penn State Institute for Computational and Data Sciences (ICDS) (RRID:SCR\_025154) for providing access to computational research infrastructure (RRID:SCR\_026424). H.T.L.\ and C.X.L.\ were partially supported by the Rising Researcher award ICDS\_RR25\_27708 from ICDS. J.O.G. and H.P. were supported by the U.S. Department of Energy (DOE), Office of Science, Office of Basic Energy Sciences, Materials Sciences and Engineering Division, under Award Number DE-SC0024135.
\end{acknowledgments}

\section*{Data availability}
The data that support the findings of this article are openly available~\cite{le_2026_zenodo}. The archive contains the code for the trajectory calculations and the figures, and the calibration data of Eq.~\eqref{eq:calibration_table} for the single coil at $V_\mathrm{bias}=0$ and $-80$\,V over $0\le\theta_i\le90^\circ$, $0\le B_i\le30$\,mT and $1.5\le K_i\le2.5$\,eV.

\appendix

\section{Paraxial orbit equation}
\label{app:paraxial_derivation}

In this appendix we derive the paraxial orbit equation, Eq.~\eqref{eq:orbit_u}, from the equations of motion, Eq.~\eqref{eq:eom}.

For the complex position $w$, the near-axis field of Eq.~\eqref{eq:field_expansion} gives $B_x+iB_y=e^{i\phi}B_\rho=-\frac12\mathcal{B}'(z)\,w+O(\rho^3)$. Inserting the field into Eq.~\eqref{eq:eom} gives the paraxial equations of motion
\begin{align}
\ddot w&=-\frac{iq}{m}\Big[\mathcal{B}(z)\,\dot w+\tfrac12\mathcal{B}'(z)\,\dot z\,w\Big]+O(\rho^3),
\label{eq:paraxial_transverse}
\\
\ddot z &= \tfrac{q}{m}E + O(\rho^2),
\label{eq:paraxial_axial}
\end{align}
where dots denote differentiation with respect to $t$. The first term of Eq.~\eqref{eq:paraxial_transverse} is the force of the axial field, and the second the azimuthal force of the radial field.

Integrating Eq.~\eqref{eq:paraxial_axial} from the emission point, where $\dot z(z_i)=\abs{\vbf_i}\cos\theta_i$, gives the axial velocity
\begin{align}
\dot z=\sqrt{\frac{2\mathcal{K}(z)}{m}}+O(\rho^2),
\label{eq:axial_velocity}
\end{align}
with the axial kinetic energy $\mathcal{K}(z)$ of Eq.~\eqref{eq:orbit_chi}.

By Eq.~\eqref{eq:axial_velocity}, the frame $w=e^{i\chi}u$, with the angle $\chi(z)$ of Eq.~\eqref{eq:orbit_chi}, turns along the trajectory at the Larmor frequency, $\dot\chi=-q\mathcal{B}(z)/(2m)+O(\rho^2)$. In this frame the imaginary terms of Eq.~\eqref{eq:paraxial_transverse} cancel, which leaves
\begin{align}
\ddot u=-\tfrac14 \Big(\tfrac{q}{m}\Big)^{\!2}\mathcal{B}^2(z)\,u+O(\rho^3).
\label{eq:paraxial_rotating}
\end{align}
The $O(\rho^2)$ corrections to the Larmor frequency multiply $\dot u$ or $u$ and therefore enter only at third order. Changing the independent variable from $t$ to $z$, with $\dot z^2=2\mathcal{K}(z)/m$ and $\ddot z=qE/m$, and inserting $\mathcal{K}(z)=K_i\cos^2\theta_i\,[1+\eta(z-z_i)]$ and $\mathcal{B}(z)=B_i\,b(z)$ turns Eq.~\eqref{eq:paraxial_rotating} into the paraxial orbit equation, Eq.~\eqref{eq:orbit_u}. The kinetic energy $K_i+qE(z-z_i)$ exceeds $\mathcal{K}(z)$ by $K_i\sin^2\theta_i$, a term of order $\theta_i^2$. With $\mathcal{K}(z)$ replaced by it, that is, with $\cos\theta_i$ set to one in $\kappa$ and $\eta$, Eqs.~\eqref{eq:orbit_chi} and~\eqref{eq:orbit_u} are the non-relativistic rotation angle and paraxial ray equation of electron optics for a uniform electric field~\cite[Eqs.~(15.9) and (15.12)]{hawkes_2018_vol1}.

The remainder of Eq.~\eqref{eq:orbit_u} acts as a source in this linear equation. Over the finite flight path, it therefore changes the solution of Eq.~\eqref{eq:offaxis_solution} and its ray slope only at third order in $\theta_i$ and $\rho_0$.

\section{Accuracy of the paraxial laws}
\label{app:paraxial_accuracy}

\begin{figure}[t]
\centering
\includegraphics[width=\linewidth]{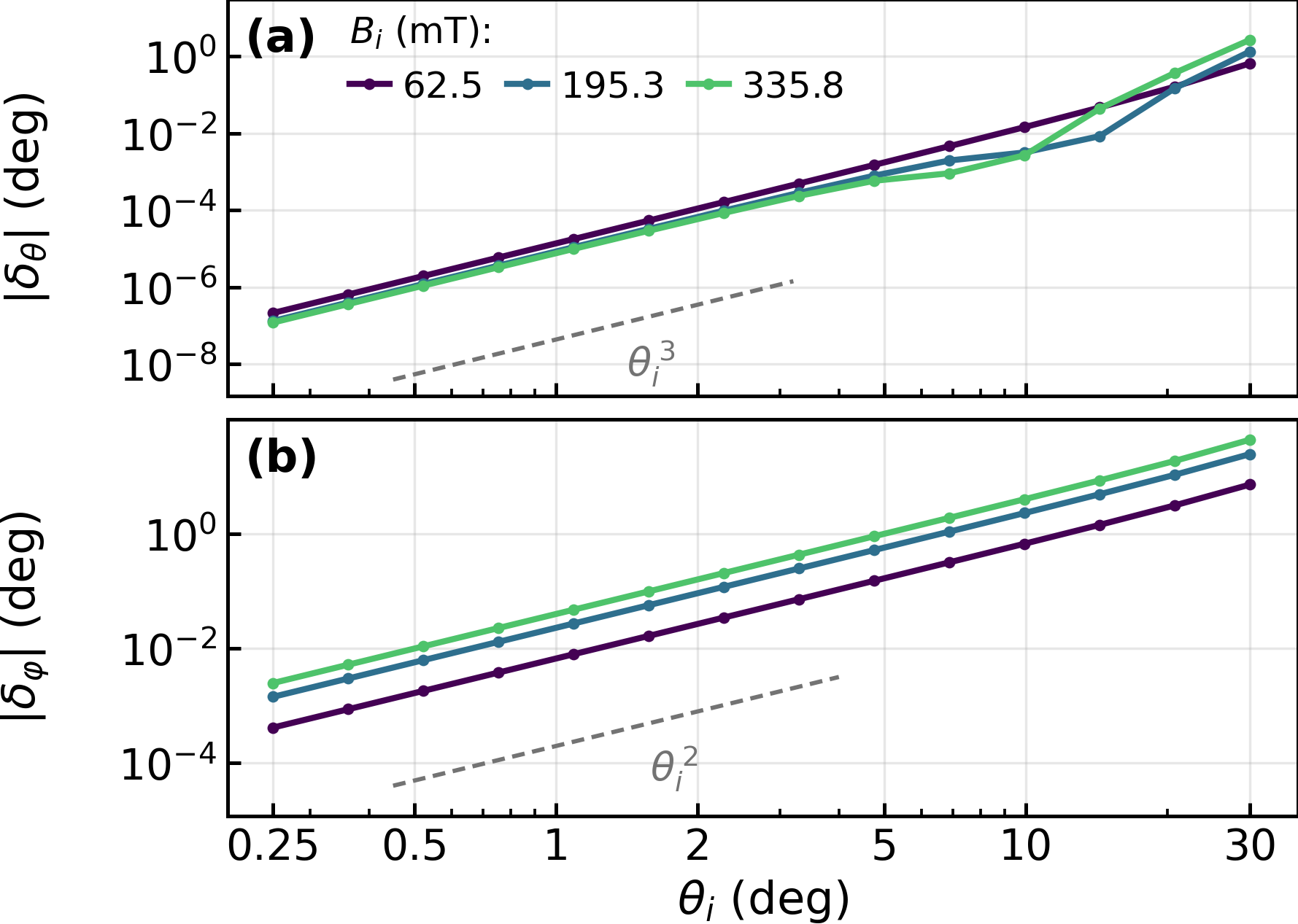}
\caption{\textbf{Error of the paraxial laws, Eqs.~(\ref{eq:contraction_law}, \ref{eq:rotation_law}).}
Magnitude of the polar residual $\delta_\theta=\theta_f-\theta_f^\mathrm{paraxial}$ (a) and of the azimuthal residual $\delta_\varphi=\varphi_f-\varphi_f^\mathrm{paraxial}$ (b) for the dipole field of Fig.~\ref{fig:paraxial_laws}, without bias and with $K_i=100$\,eV, at $B_i=62.5$, $195.3$ and $335.8$\,mT. The colored curves are full trajectory simulations of Eq.~\eqref{eq:eom}; the grey dashed lines are the power laws $\theta_i^3$ and $\theta_i^2$.}
\label{fig:paraxial_error}
\end{figure}

In this appendix we measure the deviations from the paraxial formulas, Eqs.~\eqref{eq:contraction_law} and~\eqref{eq:rotation_law}, when the emission angle $\theta_i$ is finite. Figure~\ref{fig:paraxial_error} plots the residuals $\delta_\theta=\theta_f-\theta_f^\mathrm{paraxial}$ and $\delta_\varphi=\varphi_f-\varphi_f^\mathrm{paraxial}$ of the full trajectory simulations of Eq.~\eqref{eq:eom} with respect to the paraxial formulas, over the range $0.25^\circ\le\theta_i\le30^\circ$, which covers the markers of Fig.~\ref{fig:paraxial_laws}, at three fields away from the angular foci. For small $\theta_i$, the residuals follow the power laws of the remainders in Eqs.~\eqref{eq:contraction_law} and~\eqref{eq:rotation_law}, $\delta_\theta\propto\theta_i^3$ and $\delta_\varphi\propto\theta_i^2$. The paraxial formulas are, as Fig.~\ref{fig:paraxial_error} shows, accurate enough for $\theta_i\lesssim10^\circ$ to plan a measurement, for example to locate the angular foci. The reconstruction of Sec.~\ref{sec:reconstruction} does not rely on them, since it inverts tabulated full trajectory simulations.

\section{Exact solution of the dipole lens}
\label{app:dipole_exact}

In this appendix we state the closed-form unit axial ray $R(z)$, Eq.~\eqref{eq:dipole_orbit_xi}, derive from it the contraction and rotation laws, Eq.~\eqref{eq:dipole_angles}, of Sec.~\ref{subsec:dipole_lens}, and then examine the effect of a finite flight length.

The substitution $R(z)=\sqrt z\,g(\xi)$ of the power-law model~\cite[Sec.~36.3.3]{hawkes_2018_vol2}, with $\xi(z)\equiv|\kappa| z_i^3/(4z^2)$, turns Eq.~\eqref{eq:dipole_orbit_equation} into Bessel's equation of order $\tfrac14$ for $g(\xi)$. Its solution with $R(z_i)=0$, normalized to $R'(z_i)=1$ with the Wronskian of $J_{1/4}$ and $J_{-1/4}$, is
\begin{align}
R(z)=\frac{\pi \sqrt{z_iz}}{2\sqrt2}\,\Big[&J_{1/4}\!\big(\xi_i\big)J_{-1/4}(\xi)\nonumber\\
-&J_{-1/4}\!\big(\xi_i\big)J_{1/4}(\xi)\Big],
\label{eq:dipole_orbit_xi}
\end{align}
where $J_\nu$ is the Bessel function of the first kind of order $\nu$ and $\xi_i\equiv\xi(z_i)=|\kappa|z_i/4$.

Far from the dipole, $\xi=\xi_i(z_i/z)^2\to0$, and the small-argument expansion $J_\nu(\xi)=(\xi/2)^\nu\big[\Gamma(1+\nu)^{-1}+O(\xi^2)\big]$ turns Eq.~\eqref{eq:dipole_orbit_xi} into
\begin{align}
R(z)=c_1\,z+O(1),\qquad R'(z)=c_1+O(z^{-4}),
\label{eq:dipole_orbit_asymptotic}
\end{align}
with $c_1=\Gamma(\tfrac54)(\xi_i/2)^{-1/4}J_{1/4}(\xi_i)$, which has the sign of $J_{1/4}(\xi_i)$. For the dipole, $\chi'(z)=-\kappa z_i^3/(2z^3)$ by Eq.~\eqref{eq:orbit_chi}, so that, by Eq.~\eqref{eq:dipole_orbit_asymptotic}, the imaginary part $\chi'(z_f)R(z_f)$ of the factor $\mathcal{R}$ of Eq.~\eqref{eq:arrival_slope} vanishes as $z_f^{-2}$ and $\mathcal{R}\to c_1$ as $z_f\to\infty$. The modulus $\abs{\mathcal{R}}$ thus tends to $\abs{c_1}$, the first line of Eq.~\eqref{eq:dipole_angles}. The phase $\arg\mathcal{R}$ tends to $n\pi$, with $n=0$ for $J_{1/4}(\xi_i)>0$ and $n=1$ for $J_{1/4}(\xi_i)<0$, and jumps at the angular foci $c_1=0$, where $\mathcal{R}\to0$, so that $\theta_f$ vanishes and $\varphi_f$ is undefined. Integrating $\chi'(z)$ from $z_i$ to infinity gives $\chi(\infty)=-\kappa z_i/4$, and Eq.~\eqref{eq:rotation_law} becomes the second line of Eq.~\eqref{eq:dipole_angles}.

\begin{figure}[t]
\centering
\includegraphics[width=\linewidth]{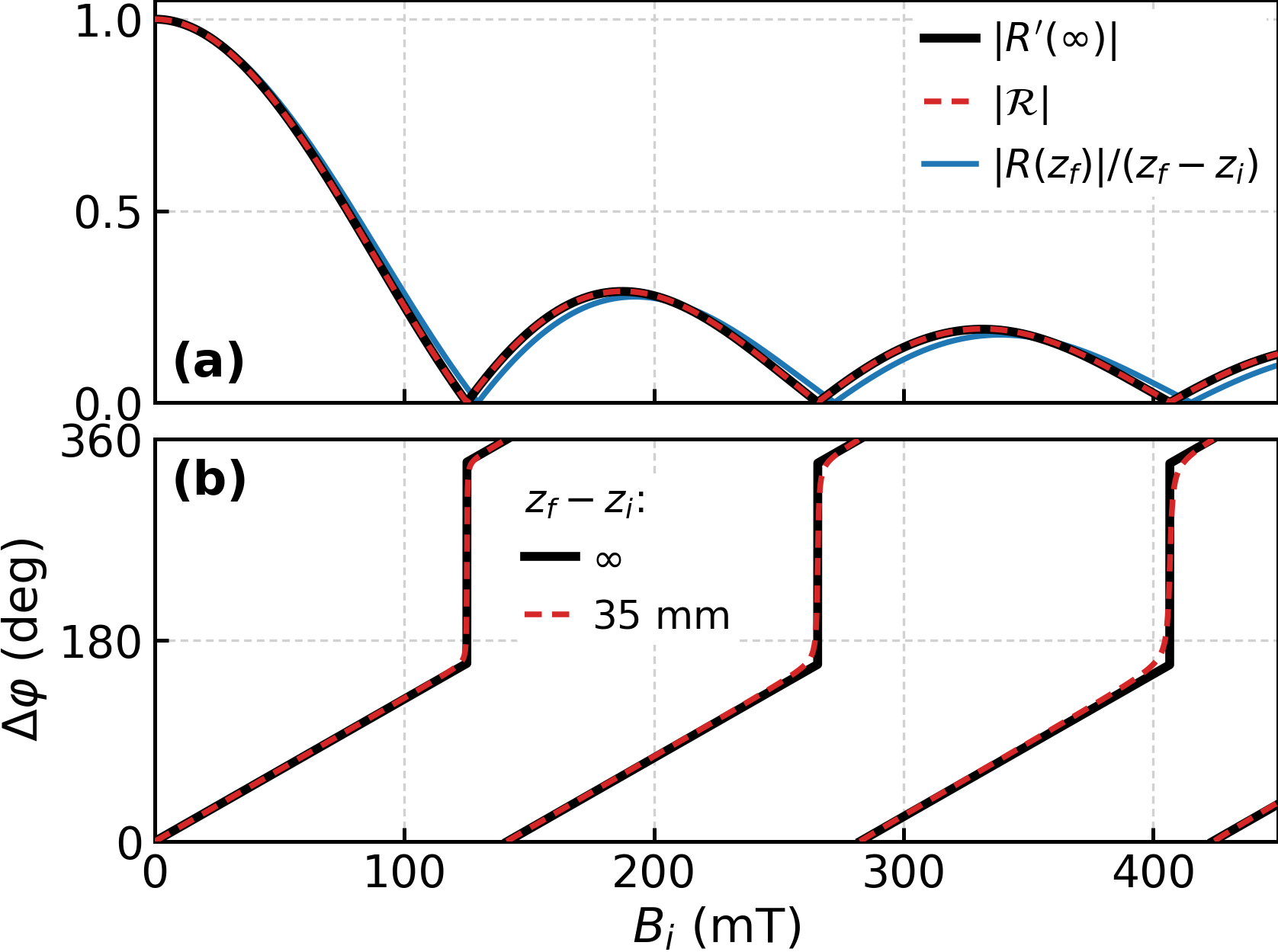}
\caption{\textbf{The closed-form dipole lens.}
(a) The contraction factor $\tan\theta_f/\tan\theta_i=\abs{\mathcal{R}}$ of Eq.~\eqref{eq:contraction_law} and the normalized arrival radius $|R(z_f)|/(z_f-z_i)$, whose zeros are the fields at which the real-space focus lands at the analyzer, both from the numerical solution of Eq.~\eqref{eq:dipole_orbit_equation}, and their common limit $|R'(\infty)|$ for $z_f\rightarrow\infty$, Eq.~\eqref{eq:dipole_angles}, whose zeros are the angular foci. (b) Rotation $\Delta\varphi=\varphi_f-\varphi_i$ from the same numerical solution inserted in Eq.~\eqref{eq:rotation_law} (red dashed) and its limit for $z_f\rightarrow\infty$, Eq.~\eqref{eq:dipole_angles} (black). Parameters: dipole at the origin, $K_i=100$\,eV, $z_i=3$\,mm, $z_f=38$\,mm, no bias.}
\label{fig:dipole_closed_form}
\end{figure}

Figure~\ref{fig:dipole_closed_form} tests the limit $z_f\to\infty$ for the dipole of Fig.~\ref{fig:paraxial_laws} at $K_i=100$\,eV, by comparing Eq.~\eqref{eq:dipole_angles} with Eqs.~(\ref{eq:contraction_law}, \ref{eq:rotation_law}) evaluated with the numerical solution of Eq.~\eqref{eq:dipole_orbit_equation} at the finite flight length $z_f-z_i=35$\,mm. The two contractions in panel (a) agree to within $3.0\times10^{-3}$, and the real-space foci, the zeros of $R(z_f)$, lie just above the angular foci and merge with them as $z_f\to\infty$. The two rotations in panel (b) differ by at most $4.9^\circ$ except within $15$\,mT of the angular foci.

\section{Absolute arrival angles}
\label{app:absolute_arrival_angles}

\begin{figure}[t]
\centering
\includegraphics[width=\linewidth]{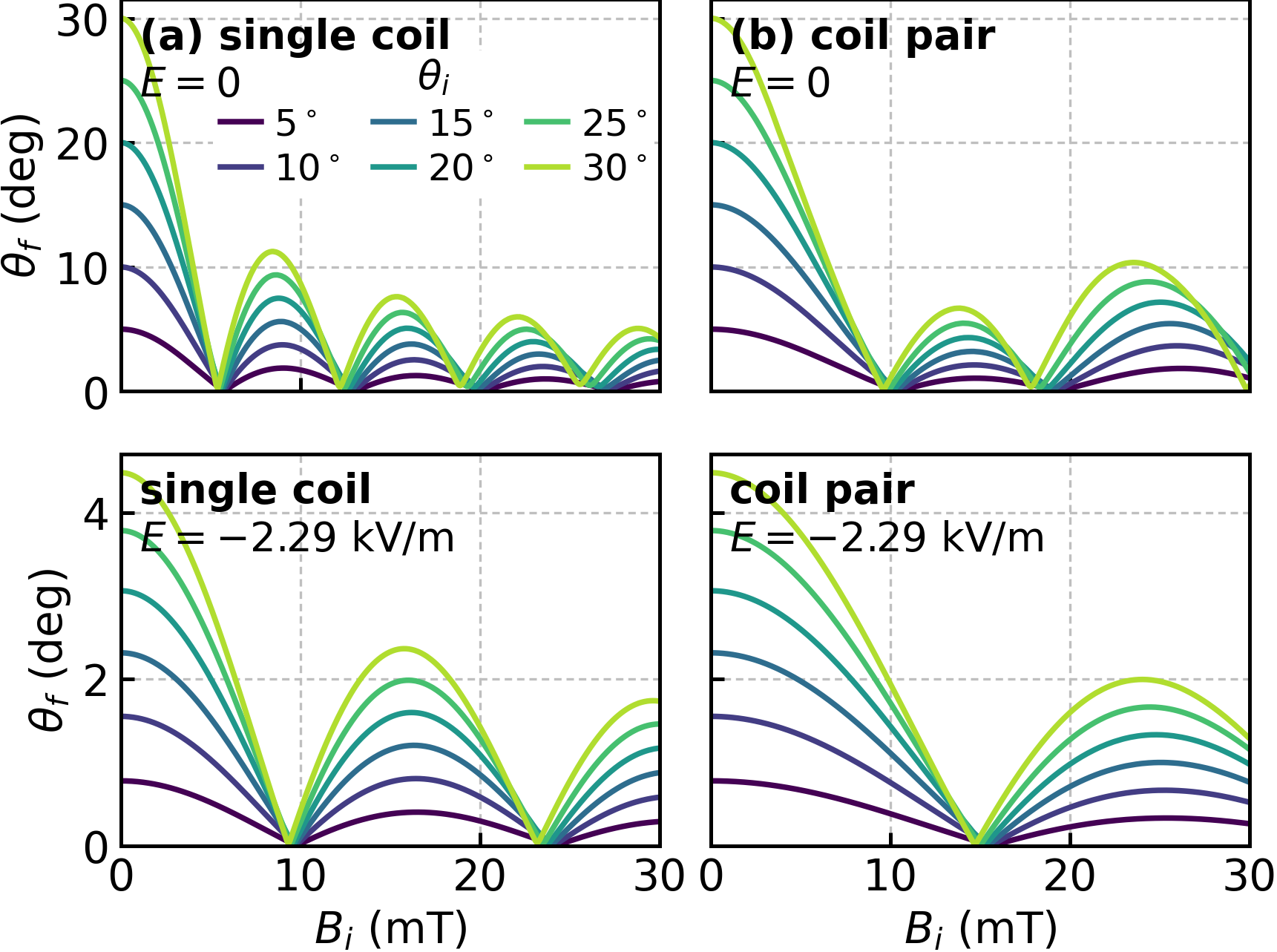}
\caption{\textbf{Absolute arrival angles for the four configurations of Fig.~\ref{fig:field_design}.}
Arrival angle $\theta_f$ from full trajectory simulations of Eq.~\eqref{eq:eom} versus $B_i$, for emission angles $\theta_i=5$, $10$, $15$, $20$, $25$ and $30^\circ$, colored from dark to light as keyed in panel (a). (a) The single coil; (b) the coil pair of Fig.~\ref{fig:field_design}(b). Upper panels, without bias; lower panels, at the bias field $E=-2.29$\,kV/m. Parameters: $K_i=2$\,eV, $\varphi_i=0$, $z_i=-0.5$\,mm, $z_f-z_i=35$\,mm.}
\label{fig:absolute_arrival_angles}
\end{figure}

Figure~\ref{fig:field_design}(a,b) plots the relative contraction in the paraxial limit $\theta_i\to0$ for both coil geometries, with and without bias. Figure~\ref{fig:absolute_arrival_angles} gives the absolute arrival angle $\theta_f(B_i)$ from full trajectory simulations for the same four configurations, over an emission fan \mbox{$\theta_i=5^\circ$ to $30^\circ$}. At finite $\theta_i$ the arrival angle does not vanish at the angular focus but passes through a minimum, whose field depends on $\theta_i$. Within each panel, the field of the first minimum varies across the fan, between its smallest and largest value, by $7\%$ for the single coil and $10\%$ for the coil pair without bias, upper panels, and by $5\%$ and $6\%$ for the same two geometries at the bias field $E=-2.29$\,kV/m, lower panels. The reconstruction of Sec.~\ref{sec:reconstruction} carries this dependence exactly, since it inverts the tabulated $\theta_f(\theta_i)$ angle by angle.

\section{Emission away from the axis}
\label{app:off_axis}

In this appendix we compare the first-order arrival ray slope of Eq.~\eqref{eq:offaxis_slope} with full trajectory simulations, which extend the spot broadening of Sec.~\ref{subsec:spot} to all emission angles.

At finite $\theta_i$, the shift of the arrival direction caused by off-axis emission can depend on both the emission direction $(\theta_i,\varphi_i)$ and the emission point $w_0$. We therefore describe the electron by its transverse momenta at emission and arrival, $k_i=k\sin\theta_i\,e^{i\varphi_i}=k_{i,x}+ik_{i,y}$ and $k_f=k\sin\theta_f\,e^{i\varphi_f}=k_{f,x}+ik_{f,y}$, read, like the emission point $w_0=x_0+iy_0$, as two-component vectors, and use the real $2\times2$ Jacobian matrices
\begin{equation}
\frac{\partial k_f}{\partial w_0}=\begin{pmatrix}\frac{\partial k_{f,x}}{\partial x_0}&\frac{\partial k_{f,x}}{\partial y_0}\\[4pt]\frac{\partial k_{f,y}}{\partial x_0}&\frac{\partial k_{f,y}}{\partial y_0}\end{pmatrix},\ %
\frac{\partial k_f}{\partial k_i}=\begin{pmatrix}\frac{\partial k_{f,x}}{\partial k_{i,x}}&\frac{\partial k_{f,x}}{\partial k_{i,y}}\\[4pt]\frac{\partial k_{f,y}}{\partial k_{i,x}}&\frac{\partial k_{f,y}}{\partial k_{i,y}}\end{pmatrix},
\label{eq:spot_jacobians}
\end{equation}
both at $w_0=0$, the first at fixed $k_i$. To first order in $w_0$, the arrival momentum shifts by $(\partial k_f/\partial w_0)\,w_0$. This linear mapping stretches a circle of emission points of radius $\rho_0$ into an ellipse whose semi-axes are $\rho_0$ times the two singular values of $\partial k_f/\partial w_0$. A circular Gaussian spot of width $d$ therefore broadens the arrival momenta most along the major axis of this ellipse, by $d$ times the larger singular value. The reconstruction of Sec.~\ref{subsec:reconstruction_protocol} carries a shift of the arrival momentum back to a shift of the emission momentum through the inverse matrix $(\partial k_f/\partial k_i)^{-1}$, which turns this ellipse into an ellipse of emission momenta. The measured and the reconstructed broadening, along the major axes of the two ellipses, are therefore
\begin{align}
\Delta k_f^\mathrm{spot}&=d\,\sigma_\mathrm{max}\Big(\frac{\partial k_f}{\partial w_0}\Big),\nonumber\\
\Delta k_i^\mathrm{spot}&=d\,\sigma_\mathrm{max}\Big[\Big(\frac{\partial k_f}{\partial k_i}\Big)^{-1}\frac{\partial k_f}{\partial w_0}\Big],
\label{eq:spot_widths}
\end{align}
where $\sigma_\mathrm{max}(M)$ denotes the larger singular value of a real $2\times2$ matrix $M$.

We evaluate Eq.~\eqref{eq:spot_widths} with full trajectory simulations of Eq.~\eqref{eq:eom} for the single coil at $K_i=2$\,eV without bias, over the $(B_i,\theta_i)$ plane of Fig.~\ref{fig:invertibility}(b). By the axial symmetry of the field, the singular values do not depend on $\varphi_i$, so all electrons start at $\varphi_i=0$. Central differences give $\partial k_f/\partial w_0$ from emission points at $2\,\mu$m from the axis along $x$ and $y$, and $\partial k_f/\partial k_i$ from emission on the axis at $\theta_i\pm0.02^\circ$ and from the rotation $\partial k_f/\partial\varphi_i=ik_f$.

\begin{figure}[t]
\centering
\includegraphics[width=\linewidth]{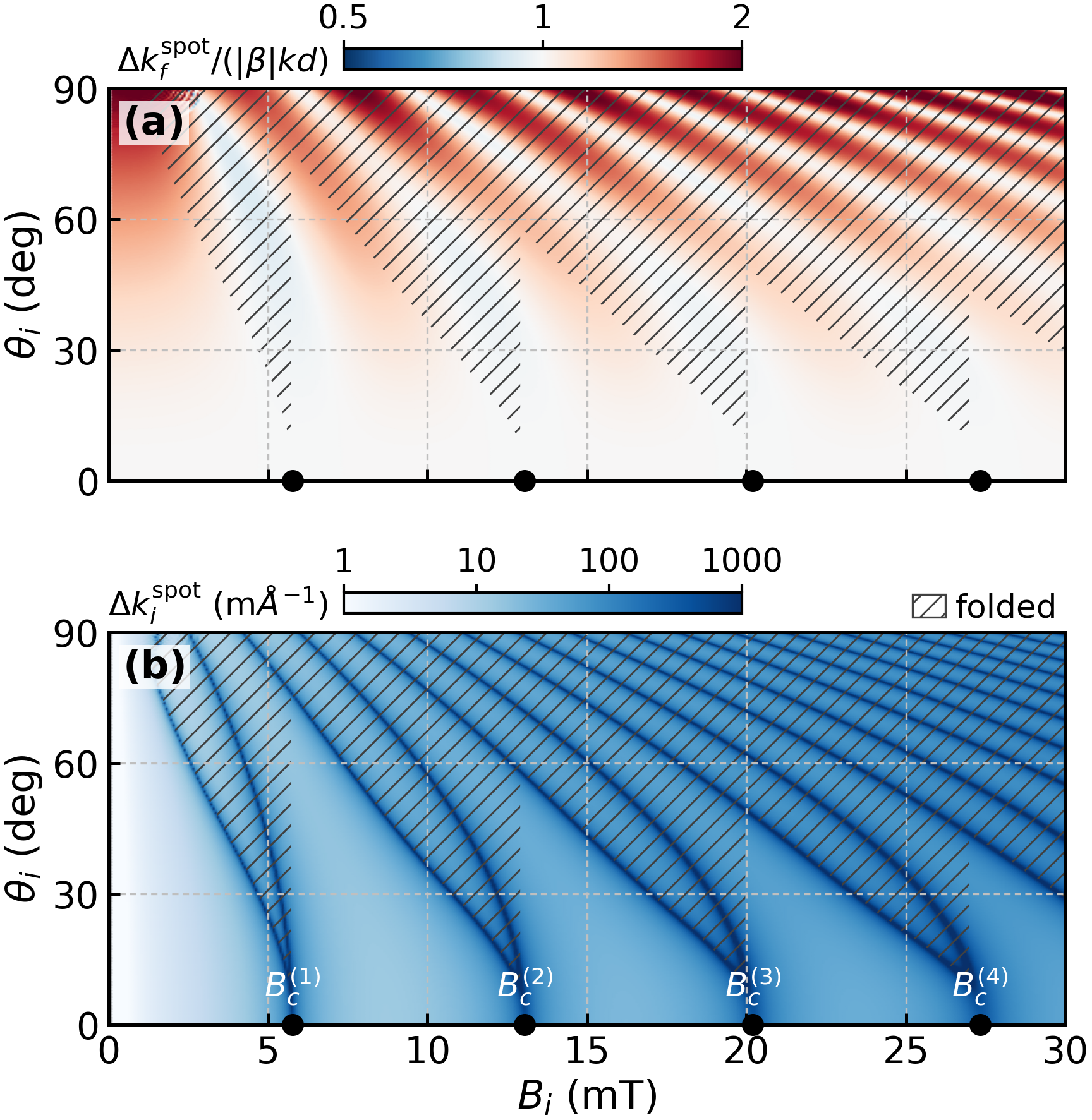}
\caption{\textbf{Spot broadening at every emission angle.}
(a) Measured broadening $\Delta k_f^\mathrm{spot}$ of Eq.~\eqref{eq:spot_widths}, divided by its first-order value $\abs{\beta}kd$. (b) Reconstructed broadening $\Delta k_i^\mathrm{spot}$ of Eq.~\eqref{eq:spot_widths}, for $d=20\,\mu$m. Hatched: the folded region of Fig.~\ref{fig:invertibility}(b). Dots: the critical fields $B_c^{(n)}$. By Eq.~\eqref{eq:scaling_law}, both panels hold at any kinetic energy $K_i$ without bias, with $B_i$ scaled by $\sqrt{K_i/(2\,\mathrm{eV})}$ and $\Delta k_i^\mathrm{spot}$ growing as $\sqrt{K_i}$. Parameters: single coil, $K_i=2$\,eV, no bias.}
\label{fig:spot_map}
\end{figure}

To first order in $\theta_i$, Eq.~\eqref{eq:offaxis_slope} gives $\partial k_f/\partial w_0=k\,e^{i\chi(z_f)}\beta$ and $\partial k_f/\partial k_i=e^{i\chi(z_f)}\mathcal{R}$. Both matrices then act as multiplication by a complex number, which rotates a vector and stretches it by the modulus of that number, so that both singular values of each matrix equal this modulus. The product in Eq.~\eqref{eq:spot_widths} thus multiplies by $\beta k/\mathcal{R}$, so that $\Delta k_f^\mathrm{spot}=\abs{\beta}kd$ and $\Delta k_i^\mathrm{spot}=\abs{\beta}kd/\abs{\mathcal{R}}$, the two curves of Fig.~\ref{fig:spot_blur}(a). Figure~\ref{fig:spot_map}(a) shows that the measured broadening stays close to its first-order value far beyond small emission angles, within $1.0\%$ for $\theta_i\le10^\circ$ and $8.9\%$ for $\theta_i\le30^\circ$. The deviation grows as $\theta_i^2$, as the terms of third order in Eq.~\eqref{eq:offaxis_slope}, such as $\theta_i^2\rho_0$, predict. At finite $\theta_i$, the shift caused by off-axis emission thus depends on the emission direction.

Figure~\ref{fig:spot_map}(b) shows that the reconstructed broadening $\Delta k_i^\mathrm{spot}$ instead grows with $\theta_i$ and diverges at the fold angle $\theta_i^\ast(B_i)$, where $\partial\theta_f/\partial\theta_i=0$ makes $\partial k_f/\partial k_i$ singular. At the fields of Fig.~\ref{fig:spot_blur}(b--d), $\Delta k_i^\mathrm{spot}$ doubles its value at normal emission $8$ to $10^\circ$ below the fold angle. The reconstruction thus amplifies the spot broadening at large emission angles through the same vanishing mapping derivative $\abs{\partial\theta_f/\partial\theta_i}$ that limits the angular resolution in Sec.~\ref{subsec:shifting_foci}.

\section{Model spectrum and reconstruction}
\label{app:model}

In this appendix we specify the model spectrum and the reconstruction of Fig.~\ref{fig:spot_blur}(b--d).
We consider a nearest-neighbor band on a triangular lattice whose hopping carries a phase $\vartheta$,
\begin{align}
\varepsilon(\kbf;B_i)=\frac{1}{\cos\vartheta}\sum_{j=1}^{3}\cos\left(\kbf\cdot\abf_j+\vartheta\right)-3,
\label{eq:model_band}
\end{align}
with the vectors $\abf_j=a\left(\cos2\pi j/3,\,\sin2\pi j/3\right)$, and normalized by $\cos\vartheta$ to fix $\varepsilon(\mathbf{0};B_i)=0$.
The phase depends on the field through $\tan\vartheta(B_i)=\sqrt{3}\,B_i/B_\mathrm{ref}$ with $B_\mathrm{ref}=16.25$\,mT. The spectral function is modeled by a Lorentzian 
\begin{align}
A(\kbf,\omega;B_i)=\frac{1}{\pi}\frac{\gamma}{\left[\varepsilon(\kbf;B_i)-\omega\right]^2+\gamma^2},
\label{eq:model_spectral}
\end{align}
where $\omega$ is the energy at which the spectral function is evaluated and $\gamma$ the Lorentzian half width. We take $a=4$\,\AA, a typical lattice scale, such as that of \BS, and pick $\omega=-0.205$ and $\gamma=0.03$, both in the dimensionless units of Eq.~\eqref{eq:model_band}. The contour $\varepsilon(\kbf;B_i)=\omega$ then lies at $\abs{\kbf}\approx0.13\,\text{\AA}^{-1}$, or $\theta_i\approx10^\circ$ to $11.5^\circ$ at $K_i=2$\,eV. The Lorentzian gives it a full width at half maximum of about $20\,\text{m\AA}^{-1}$. At each of the three fields, the band crosses $\omega$ once along every direction in the photoemission cone $\abs{\kbf}\le k$, so the contour is a single closed line. 

Since most of the spectral weight lies on the contour, far below the fold angles $\theta_i^\ast=33^\circ$, $43^\circ$ and $35^\circ$ at the three fields [Fig.~\ref{fig:invertibility}(b)], emission into the folded region has a negligible effect on the reconstruction. Only $0.6$ to $1.8\%$ of the weight lies beyond the fold angle. The measurement therefore needs no aperture that blocks emission beyond the fold angle. We compute the measured images of Fig.~\ref{fig:spot_blur}(c) with the model spectrum emitted over the whole photoemission cone. In Fig.~\ref{fig:spot_blur}(d), the reconstruction inverts the mapping $\theta_f(\theta_i)$ only in the one-to-one region $\theta_i\le\theta_i^\ast$, so it places the weight beyond the fold angle at wrong emission angles, or drops it where it arrives above $\theta_f(\theta_i^\ast)$, which no emission angle in that region reaches.

All images of Fig.~\ref{fig:spot_blur}(b--d) have square pixels of side $\delta k_0=0.785\,\mathrm{m\text{\AA}}^{-1}$, the assumed analyzer pixel. Since the model spectrum is continuous, we evaluate it on an emission grid eight times finer, of cell $\delta k_0/8$, across the square $\abs{k_x},\abs{k_y}\le0.20\,\text{\AA}^{-1}$, which holds the contour. Each emission cell carries the intensity $A(\kbf_i,\omega)$ times its area. The original images in Fig.~\ref{fig:spot_blur}(b) sum these intensities over the emission cells inside each detector pixel, without the field.

In the measured images of Fig.~\ref{fig:spot_blur}(c), every point $w_0$ of the circular Gaussian spot of width $d$ emits the model spectrum. Outside the square $\abs{k_x},\abs{k_y}\le0.20\,\text{\AA}^{-1}$, where only the tails lie, we evaluate the model spectrum on a polar grid of cells $0.025^\circ$ in $\theta_i$ by $2\pi/4096$ in $\varphi_i$. We carry each emission cell $(\theta_i,\varphi_i)$ from $w_0=\rho_0e^{i\phi_0}$ to the detector with the arrival ray slope $w'_f(w_0;\theta_i,\varphi_i)$ of a full trajectory simulation of Eq.~\eqref{eq:eom}. Since the field is axially symmetric, this ray slope is the ray slope for emission from the point $\rho_0$ on the $x$ axis, rotated about the axis by $\phi_0$,
\begin{align}
w'_f(w_0;\theta_i,\varphi_i)=e^{i\phi_0}\,w'_f(\rho_0;\theta_i,\varphi_i-\phi_0).
\label{eq:offaxis_rotation}
\end{align}
We define the off-axis shift
\begin{align}
D(\rho_0;\theta_i,\psi)=w'_f(\rho_0;\theta_i,\psi)-w'_f(0;\theta_i,\psi),
\label{eq:offaxis_table}
\end{align}
where $\psi$ is the emission azimuth relative to the direction of the emission point. The ray slope for emission on the axis, $w'_f(0;\theta_i,\psi)=\tan\theta_f(\theta_i)\,e^{i[\psi+\Delta\varphi(\theta_i)]}$, is given by the calibration data $\theta_f$ and $\Delta\varphi$ of Eq.~\eqref{eq:calibration_table} at the field $B_i$. At each field of Fig.~\ref{fig:spot_blur}(b--d), we tabulate $D$ from full trajectory simulations for $\theta_i=0$ to $89.5^\circ$ in steps of $0.5^\circ$, $\psi=0$ to $350^\circ$ in steps of $10^\circ$, and eight distances $\rho_0$ from $2$ to $43\,\mu$m, and interpolate $D/\rho_0$ linearly in all three variables. Each cell lands in the detector pixel of its transverse arrival momentum $k\sin\theta_f\,e^{i\varphi_f}$, with $\tan\theta_f=\abs{w'_f}$ and $\varphi_f=\arg w'_f$. The measured intensity sums the intensities from the points $w_0$ of a square grid of step $2.12\,\mu$m across the spot, each weighted by the spot profile. Replacing $D$ by its first-order value $e^{i\chi(z_f)}\beta\rho_0$ from Eq.~\eqref{eq:offaxis_slope} changes the measured images by at most $0.2\%$ in the relative $L^2$ norm. Figure~\ref{fig:spot_blur}(d) shows their reconstruction.

To reconstruct the intensity, we approximate the measured intensity within each raw analyzer pixel as uniform and divide the pixel into an $8\times8$ array of equal sub-pixels. The center of each sub-pixel represents the arrival momentum of its share. We first convert this arrival momentum into arrival angles and then use the inversion in Eqs.~(\ref{eq:angle_inversion}, \ref{eq:angle_inversion2}) to determine the corresponding emission angles. The reconstructed intensity is stored on a square momentum grid with the same spacing $\delta k_0$. Because a reconstructed momentum generally lies between grid centers, we distribute its intensity among the four surrounding grid cells with bilinear interpolation weights, rather than placing it entirely in one cell. This redistribution preserves the total intensity of each detector pixel and spreads it over the corresponding area of emission momentum, so that the change of angular coordinates in Eq.~\eqref{eq:intensity_transform} is accounted for numerically, without evaluating the derivative $\partial\theta_f/\partial\theta_i$.

\bibliography{main}

\begin{thebibliography}{20}%
\makeatletter
\providecommand \@ifxundefined [1]{%
 \@ifx{#1\undefined}
}%
\providecommand \@ifnum [1]{%
 \ifnum #1\expandafter \@firstoftwo
 \else \expandafter \@secondoftwo
 \fi
}%
\providecommand \@ifx [1]{%
 \ifx #1\expandafter \@firstoftwo
 \else \expandafter \@secondoftwo
 \fi
}%
\providecommand \natexlab [1]{#1}%
\providecommand \enquote  [1]{``#1''}%
\providecommand \bibnamefont  [1]{#1}%
\providecommand \bibfnamefont [1]{#1}%
\providecommand \citenamefont [1]{#1}%
\providecommand \href@noop [0]{\@secondoftwo}%
\providecommand \href [0]{\begingroup \@sanitize@url \@href}%
\providecommand \@href[1]{\@@startlink{#1}\@@href}%
\providecommand \@@href[1]{\endgroup#1\@@endlink}%
\providecommand \@sanitize@url [0]{\catcode `\\12\catcode `\$12\catcode
  `\&12\catcode `\#12\catcode `\^12\catcode `\_12\catcode `\%12\relax}%
\providecommand \@@startlink[1]{}%
\providecommand \@@endlink[0]{}%
\providecommand \url  [0]{\begingroup\@sanitize@url \@url }%
\providecommand \@url [1]{\endgroup\@href {#1}{\urlprefix }}%
\providecommand \urlprefix  [0]{URL }%
\providecommand \Eprint [0]{\href }%
\providecommand \doibase [0]{https://doi.org/}%
\providecommand \selectlanguage [0]{\@gobble}%
\providecommand \bibinfo  [0]{\@secondoftwo}%
\providecommand \bibfield  [0]{\@secondoftwo}%
\providecommand \translation [1]{[#1]}%
\providecommand \BibitemOpen [0]{}%
\providecommand \bibitemStop [0]{}%
\providecommand \bibitemNoStop [0]{.\EOS\space}%
\providecommand \EOS [0]{\spacefactor3000\relax}%
\providecommand \BibitemShut  [1]{\csname bibitem#1\endcsname}%
\let\auto@bib@innerbib\@empty
\bibitem [{\citenamefont {Damascelli}(2004)}]{Damascelli_2004}%
  \BibitemOpen
  \bibfield  {author} {\bibinfo {author} {\bibfnamefont {A.}~\bibnamefont
  {Damascelli}},\ }\bibfield  {title} {\bibinfo {title} {Probing the electronic
  structure of complex systems by arpes},\ }\href
  {https://doi.org/10.1238/Physica.Topical.109a00061} {\bibfield  {journal}
  {\bibinfo  {journal} {Physica Scripta}\ }\textbf {\bibinfo {volume} {2004}},\
  \bibinfo {pages} {61} (\bibinfo {year} {2004})}\BibitemShut {NoStop}%
\bibitem [{\citenamefont {Sobota}\ \emph {et~al.}(2021)\citenamefont {Sobota},
  \citenamefont {He},\ and\ \citenamefont {Shen}}]{sobota_2021}%
  \BibitemOpen
  \bibfield  {author} {\bibinfo {author} {\bibfnamefont {J.~A.}\ \bibnamefont
  {Sobota}}, \bibinfo {author} {\bibfnamefont {Y.}~\bibnamefont {He}},\ and\
  \bibinfo {author} {\bibfnamefont {Z.-X.}\ \bibnamefont {Shen}},\ }\bibfield
  {title} {\bibinfo {title} {Angle-resolved photoemission studies of quantum
  materials},\ }\href {https://doi.org/10.1103/RevModPhys.93.025006} {\bibfield
   {journal} {\bibinfo  {journal} {Rev. Mod. Phys.}\ }\textbf {\bibinfo
  {volume} {93}},\ \bibinfo {pages} {025006} (\bibinfo {year}
  {2021})}\BibitemShut {NoStop}%
\bibitem [{\citenamefont {Boschini}\ \emph {et~al.}(2024)\citenamefont
  {Boschini}, \citenamefont {Zonno},\ and\ \citenamefont
  {Damascelli}}]{boschini_2024}%
  \BibitemOpen
  \bibfield  {author} {\bibinfo {author} {\bibfnamefont {F.}~\bibnamefont
  {Boschini}}, \bibinfo {author} {\bibfnamefont {M.}~\bibnamefont {Zonno}},\
  and\ \bibinfo {author} {\bibfnamefont {A.}~\bibnamefont {Damascelli}},\
  }\bibfield  {title} {\bibinfo {title} {Time-resolved arpes studies of quantum
  materials},\ }\href {https://doi.org/10.1103/RevModPhys.96.015003} {\bibfield
   {journal} {\bibinfo  {journal} {Rev. Mod. Phys.}\ }\textbf {\bibinfo
  {volume} {96}},\ \bibinfo {pages} {015003} (\bibinfo {year}
  {2024})}\BibitemShut {NoStop}%
\bibitem [{\citenamefont {Huang}\ \emph {et~al.}(2023)\citenamefont {Huang},
  \citenamefont {Yue}, \citenamefont {Baydin}, \citenamefont {Zhu},
  \citenamefont {Nojiri}, \citenamefont {Kono}, \citenamefont {He},\ and\
  \citenamefont {Yi}}]{huang_2023}%
  \BibitemOpen
  \bibfield  {author} {\bibinfo {author} {\bibfnamefont {J.}~\bibnamefont
  {Huang}}, \bibinfo {author} {\bibfnamefont {Z.}~\bibnamefont {Yue}}, \bibinfo
  {author} {\bibfnamefont {A.}~\bibnamefont {Baydin}}, \bibinfo {author}
  {\bibfnamefont {H.}~\bibnamefont {Zhu}}, \bibinfo {author} {\bibfnamefont
  {H.}~\bibnamefont {Nojiri}}, \bibinfo {author} {\bibfnamefont
  {J.}~\bibnamefont {Kono}}, \bibinfo {author} {\bibfnamefont {Y.}~\bibnamefont
  {He}},\ and\ \bibinfo {author} {\bibfnamefont {M.}~\bibnamefont {Yi}},\
  }\bibfield  {title} {\bibinfo {title} {Angle-resolved photoemission
  spectroscopy with an in situ tunable magnetic field},\ }\href
  {https://doi.org/10.1063/5.0157031} {\bibfield  {journal} {\bibinfo
  {journal} {Review of Scientific Instruments}\ }\textbf {\bibinfo {volume}
  {94}},\ \bibinfo {pages} {093902} (\bibinfo {year} {2023})}\BibitemShut
  {NoStop}%
\bibitem [{\citenamefont {Ryu}\ \emph {et~al.}(2023)\citenamefont {Ryu},
  \citenamefont {Reichenbach}, \citenamefont {Jozwiak}, \citenamefont
  {Bostwick}, \citenamefont {Richter}, \citenamefont {Seyller},\ and\
  \citenamefont {Rotenberg}}]{ryu_2023}%
  \BibitemOpen
  \bibfield  {author} {\bibinfo {author} {\bibfnamefont {S.~H.}\ \bibnamefont
  {Ryu}}, \bibinfo {author} {\bibfnamefont {G.}~\bibnamefont {Reichenbach}},
  \bibinfo {author} {\bibfnamefont {C.~M.}\ \bibnamefont {Jozwiak}}, \bibinfo
  {author} {\bibfnamefont {A.}~\bibnamefont {Bostwick}}, \bibinfo {author}
  {\bibfnamefont {P.}~\bibnamefont {Richter}}, \bibinfo {author} {\bibfnamefont
  {T.}~\bibnamefont {Seyller}},\ and\ \bibinfo {author} {\bibfnamefont
  {E.}~\bibnamefont {Rotenberg}},\ }\bibfield  {title} {\bibinfo {title}
  {{magnetoARPES: Angle Resolved Photoemission Spectroscopy with magnetic field
  control}},\ }\href {https://doi.org/10.1016/j.elspec.2023.147357} {\bibfield
  {journal} {\bibinfo  {journal} {Journal of Electron Spectroscopy and Related
  Phenomena}\ }\textbf {\bibinfo {volume} {266}},\ \bibinfo {pages} {147357}
  (\bibinfo {year} {2023})}\BibitemShut {NoStop}%
\bibitem [{\citenamefont {Li}\ \emph {et~al.}(2025)\citenamefont {Li},
  \citenamefont {Wanichwecharungruang}, \citenamefont {Guo}, \citenamefont
  {Chioar}, \citenamefont {Nandakumaran}, \citenamefont {Ramberger},
  \citenamefont {Li}, \citenamefont {Kang}, \citenamefont {Yang}, \citenamefont
  {Lu}, \citenamefont {Hashimoto}, \citenamefont {Du}, \citenamefont
  {Leighton}, \citenamefont {Schiffer}, \citenamefont {Ma}, \citenamefont
  {Yi},\ and\ \citenamefont {He}}]{Li_2025}%
  \BibitemOpen
  \bibfield  {author} {\bibinfo {author} {\bibfnamefont {W.}~\bibnamefont
  {Li}}, \bibinfo {author} {\bibfnamefont {W.}~\bibnamefont
  {Wanichwecharungruang}}, \bibinfo {author} {\bibfnamefont {M.}~\bibnamefont
  {Guo}}, \bibinfo {author} {\bibfnamefont {I.-A.}\ \bibnamefont {Chioar}},
  \bibinfo {author} {\bibfnamefont {N.}~\bibnamefont {Nandakumaran}}, \bibinfo
  {author} {\bibfnamefont {J.}~\bibnamefont {Ramberger}}, \bibinfo {author}
  {\bibfnamefont {S.}~\bibnamefont {Li}}, \bibinfo {author} {\bibfnamefont
  {Z.}~\bibnamefont {Kang}}, \bibinfo {author} {\bibfnamefont {J.}~\bibnamefont
  {Yang}}, \bibinfo {author} {\bibfnamefont {D.}~\bibnamefont {Lu}}, \bibinfo
  {author} {\bibfnamefont {M.}~\bibnamefont {Hashimoto}}, \bibinfo {author}
  {\bibfnamefont {C.~R.}\ \bibnamefont {Du}}, \bibinfo {author} {\bibfnamefont
  {C.}~\bibnamefont {Leighton}}, \bibinfo {author} {\bibfnamefont
  {P.}~\bibnamefont {Schiffer}}, \bibinfo {author} {\bibfnamefont
  {Q.}~\bibnamefont {Ma}}, \bibinfo {author} {\bibfnamefont {M.}~\bibnamefont
  {Yi}},\ and\ \bibinfo {author} {\bibfnamefont {Y.}~\bibnamefont {He}},\
  }\bibfield  {title} {\bibinfo {title} {Sub-tesla on-chip nanomagnetic
  metamaterial platform for angle-resolved photoemission spectroscopy},\ }\href
  {https://doi.org/10.1021/acs.jpclett.5c03075} {\bibfield  {journal} {\bibinfo
   {journal} {J. Phys. Chem. Lett.}\ }\textbf {\bibinfo {volume} {16}},\
  \bibinfo {pages} {12947} (\bibinfo {year} {2025})}\BibitemShut {NoStop}%
\bibitem [{\citenamefont {Huang}\ \emph {et~al.}(2026)\citenamefont {Huang},
  \citenamefont {Ren}, \citenamefont {Tan}, \citenamefont {Hyun}, \citenamefont
  {Zhang}, \citenamefont {Hulse}, \citenamefont {Liu}, \citenamefont
  {DeStefano}, \citenamefont {Xie}, \citenamefont {Yue}, \citenamefont {Kono},
  \citenamefont {Dai}, \citenamefont {He}, \citenamefont {Pulkkinen},
  \citenamefont {Minár}, \citenamefont {Chu}, \citenamefont {Wang},
  \citenamefont {Yan}, \citenamefont {Fernandes},\ and\ \citenamefont
  {Yi}}]{huang_2026}%
  \BibitemOpen
  \bibfield  {author} {\bibinfo {author} {\bibfnamefont {J.}~\bibnamefont
  {Huang}}, \bibinfo {author} {\bibfnamefont {Z.}~\bibnamefont {Ren}}, \bibinfo
  {author} {\bibfnamefont {H.}~\bibnamefont {Tan}}, \bibinfo {author}
  {\bibfnamefont {J.}~\bibnamefont {Hyun}}, \bibinfo {author} {\bibfnamefont
  {Y.}~\bibnamefont {Zhang}}, \bibinfo {author} {\bibfnamefont {T.~A.}\
  \bibnamefont {Hulse}}, \bibinfo {author} {\bibfnamefont {Z.}~\bibnamefont
  {Liu}}, \bibinfo {author} {\bibfnamefont {J.~M.}\ \bibnamefont {DeStefano}},
  \bibinfo {author} {\bibfnamefont {Y.}~\bibnamefont {Xie}}, \bibinfo {author}
  {\bibfnamefont {Z.}~\bibnamefont {Yue}}, \bibinfo {author} {\bibfnamefont
  {J.}~\bibnamefont {Kono}}, \bibinfo {author} {\bibfnamefont {P.}~\bibnamefont
  {Dai}}, \bibinfo {author} {\bibfnamefont {Y.}~\bibnamefont {He}}, \bibinfo
  {author} {\bibfnamefont {A.}~\bibnamefont {Pulkkinen}}, \bibinfo {author}
  {\bibfnamefont {J.}~\bibnamefont {Minár}}, \bibinfo {author} {\bibfnamefont
  {J.-H.}\ \bibnamefont {Chu}}, \bibinfo {author} {\bibfnamefont
  {Z.}~\bibnamefont {Wang}}, \bibinfo {author} {\bibfnamefont {B.}~\bibnamefont
  {Yan}}, \bibinfo {author} {\bibfnamefont {R.~M.}\ \bibnamefont {Fernandes}},\
  and\ \bibinfo {author} {\bibfnamefont {M.}~\bibnamefont {Yi}},\ }\bibfield
  {title} {\bibinfo {title} {Magnetic field-induced momentum-dependent symmetry
  breaking in a kagome superconductor},\ }\bibfield  {journal} {\bibinfo
  {journal} {Nature Physics}\ }\href
  {https://doi.org/10.1038/s41567-026-03205-7} {10.1038/s41567-026-03205-7}
  (\bibinfo {year} {2026})\BibitemShut {NoStop}%
\bibitem [{\citenamefont {Obando-Guevara}\ \emph {et~al.}(2026)\citenamefont
  {Obando-Guevara}, \citenamefont {Le}, \citenamefont {Corcino~Aracena},
  \citenamefont {Singha}, \citenamefont {Lee}, \citenamefont {Guan},
  \citenamefont {Mao}, \citenamefont {Jin}, \citenamefont {Liu},\ and\
  \citenamefont {Pfau}}]{obando_2026}%
  \BibitemOpen
  \bibfield  {author} {\bibinfo {author} {\bibfnamefont {J.}~\bibnamefont
  {Obando-Guevara}}, \bibinfo {author} {\bibfnamefont {H.-T.}\ \bibnamefont
  {Le}}, \bibinfo {author} {\bibfnamefont {E.}~\bibnamefont {Corcino~Aracena}},
  \bibinfo {author} {\bibfnamefont {S.}~\bibnamefont {Singha}}, \bibinfo
  {author} {\bibfnamefont {K.}~\bibnamefont {Lee}}, \bibinfo {author}
  {\bibfnamefont {Y.}~\bibnamefont {Guan}}, \bibinfo {author} {\bibfnamefont
  {Z.}~\bibnamefont {Mao}}, \bibinfo {author} {\bibfnamefont {D.}~\bibnamefont
  {Jin}}, \bibinfo {author} {\bibfnamefont {C.}~\bibnamefont {Liu}},\ and\
  \bibinfo {author} {\bibfnamefont {H.}~\bibnamefont {Pfau}},\ }\bibfield
  {title} {\bibinfo {title} {High-resolution angle-resolved photoemission
  spectroscopy with tunable magnetic field},\ }\href
  {https://doi.org/10.1063/5.0343229} {\bibfield  {journal} {\bibinfo
  {journal} {Review of Scientific Instruments}\ }\textbf {\bibinfo {volume}
  {97}},\ \bibinfo {pages} {093907} (\bibinfo {year} {2026})}\BibitemShut
  {NoStop}%
\bibitem [{\citenamefont {Hawkes}\ and\ \citenamefont
  {Kasper}(2018{\natexlab{a}})}]{hawkes_2018_vol2}%
  \BibitemOpen
  \bibfield  {author} {\bibinfo {author} {\bibfnamefont {P.~W.}\ \bibnamefont
  {Hawkes}}\ and\ \bibinfo {author} {\bibfnamefont {E.}~\bibnamefont
  {Kasper}},\ }\href@noop {} {\emph {\bibinfo {title} {Principles of Electron
  Optics}}},\ \bibinfo {edition} {2nd}\ ed.,\ Vol.~\bibinfo {volume} {2}\
  (\bibinfo  {publisher} {Academic Press},\ \bibinfo {address} {London},\
  \bibinfo {year} {2018})\BibitemShut {NoStop}%
\bibitem [{\citenamefont {Busch}(1926)}]{busch_1926}%
  \BibitemOpen
  \bibfield  {author} {\bibinfo {author} {\bibfnamefont {H.}~\bibnamefont
  {Busch}},\ }\bibfield  {title} {\bibinfo {title} {Berechnung der {B}ahn von
  {K}athodenstrahlen im axialsymmetrischen elektromagnetischen {F}elde},\
  }\href {https://doi.org/10.1002/andp.19263862507} {\bibfield  {journal}
  {\bibinfo  {journal} {Annalen der Physik}\ }\textbf {\bibinfo {volume}
  {386}},\ \bibinfo {pages} {974} (\bibinfo {year} {1926})}\BibitemShut
  {NoStop}%
\bibitem [{\citenamefont {Busch}(1927)}]{busch_1927}%
  \BibitemOpen
  \bibfield  {author} {\bibinfo {author} {\bibfnamefont {H.}~\bibnamefont
  {Busch}},\ }\bibfield  {title} {\bibinfo {title} {{\"U}ber die
  {W}irkungsweise der {K}onzentrierungsspule bei der {B}raunschen
  {R}{\"o}hre},\ }\href {https://doi.org/10.1007/BF01656203} {\bibfield
  {journal} {\bibinfo  {journal} {Archiv f{\"u}r Elektrotechnik}\ }\textbf
  {\bibinfo {volume} {18}},\ \bibinfo {pages} {583} (\bibinfo {year}
  {1927})}\BibitemShut {NoStop}%
\bibitem [{\citenamefont {Hawkes}\ and\ \citenamefont
  {Kasper}(2018{\natexlab{b}})}]{hawkes_2018_vol1}%
  \BibitemOpen
  \bibfield  {author} {\bibinfo {author} {\bibfnamefont {P.~W.}\ \bibnamefont
  {Hawkes}}\ and\ \bibinfo {author} {\bibfnamefont {E.}~\bibnamefont
  {Kasper}},\ }\href@noop {} {\emph {\bibinfo {title} {Principles of Electron
  Optics}}},\ \bibinfo {edition} {2nd}\ ed.,\ Vol.~\bibinfo {volume} {1}\
  (\bibinfo  {publisher} {Academic Press},\ \bibinfo {address} {London},\
  \bibinfo {year} {2018})\BibitemShut {NoStop}%
\bibitem [{\citenamefont {Gianola}(1952)}]{gianola_1952}%
  \BibitemOpen
  \bibfield  {author} {\bibinfo {author} {\bibfnamefont {U.~F.}\ \bibnamefont
  {Gianola}},\ }\bibfield  {title} {\bibinfo {title} {Investigation of magnetic
  lenses having the axial field {$H(0,z)=\gamma/z^n$}},\ }\href
  {https://doi.org/10.1088/0370-1301/65/8/309} {\bibfield  {journal} {\bibinfo
  {journal} {Proceedings of the Physical Society. Section B}\ }\textbf
  {\bibinfo {volume} {65}},\ \bibinfo {pages} {597} (\bibinfo {year}
  {1952})}\BibitemShut {NoStop}%
\bibitem [{\citenamefont {Hawkes}(2002)}]{hawkes_2002}%
  \BibitemOpen
  \bibfield  {author} {\bibinfo {author} {\bibfnamefont {P.~W.}\ \bibnamefont
  {Hawkes}},\ }\bibfield  {title} {\bibinfo {title} {On the optical properties
  of magnetic lenses with fields of the form {$B(z)\propto z^{-n}$}, $n=2$, 3,
  4},\ }\href {https://doi.org/10.1078/0030-4026-00154} {\bibfield  {journal}
  {\bibinfo  {journal} {Optik}\ }\textbf {\bibinfo {volume} {113}},\ \bibinfo
  {pages} {273} (\bibinfo {year} {2002})}\BibitemShut {NoStop}%
\bibitem [{\citenamefont {Dormand}\ and\ \citenamefont
  {Prince}(1980)}]{dormand_1980}%
  \BibitemOpen
  \bibfield  {author} {\bibinfo {author} {\bibfnamefont {J.~R.}\ \bibnamefont
  {Dormand}}\ and\ \bibinfo {author} {\bibfnamefont {P.~J.}\ \bibnamefont
  {Prince}},\ }\bibfield  {title} {\bibinfo {title} {A family of embedded
  {R}unge--{K}utta formulae},\ }\href
  {https://doi.org/10.1016/0771-050X(80)90013-3} {\bibfield  {journal}
  {\bibinfo  {journal} {Journal of Computational and Applied Mathematics}\
  }\textbf {\bibinfo {volume} {6}},\ \bibinfo {pages} {19} (\bibinfo {year}
  {1980})}\BibitemShut {NoStop}%
\bibitem [{\citenamefont {Ortner}\ and\ \citenamefont
  {Coliado~Bandeira}(2020)}]{magpylib}%
  \BibitemOpen
  \bibfield  {author} {\bibinfo {author} {\bibfnamefont {M.}~\bibnamefont
  {Ortner}}\ and\ \bibinfo {author} {\bibfnamefont {L.~G.}\ \bibnamefont
  {Coliado~Bandeira}},\ }\bibfield  {title} {\bibinfo {title} {Magpylib: A free
  {Python} package for magnetic field computation},\ }\href
  {https://doi.org/10.1016/j.softx.2020.100466} {\bibfield  {journal} {\bibinfo
   {journal} {SoftwareX}\ }\textbf {\bibinfo {volume} {11}},\ \bibinfo {pages}
  {100466} (\bibinfo {year} {2020})}\BibitemShut {NoStop}%
\bibitem [{\citenamefont {Gauthier}\ \emph {et~al.}(2021)\citenamefont
  {Gauthier}, \citenamefont {Sobota}, \citenamefont {Pfau}, \citenamefont
  {Gauthier}, \citenamefont {Soifer}, \citenamefont {Bachmann}, \citenamefont
  {Fisher}, \citenamefont {Shen},\ and\ \citenamefont
  {Kirchmann}}]{Gauthier_2021}%
  \BibitemOpen
  \bibfield  {author} {\bibinfo {author} {\bibfnamefont {N.}~\bibnamefont
  {Gauthier}}, \bibinfo {author} {\bibfnamefont {J.~A.}\ \bibnamefont
  {Sobota}}, \bibinfo {author} {\bibfnamefont {H.}~\bibnamefont {Pfau}},
  \bibinfo {author} {\bibfnamefont {A.}~\bibnamefont {Gauthier}}, \bibinfo
  {author} {\bibfnamefont {H.}~\bibnamefont {Soifer}}, \bibinfo {author}
  {\bibfnamefont {M.~D.}\ \bibnamefont {Bachmann}}, \bibinfo {author}
  {\bibfnamefont {I.~R.}\ \bibnamefont {Fisher}}, \bibinfo {author}
  {\bibfnamefont {Z.-X.}\ \bibnamefont {Shen}},\ and\ \bibinfo {author}
  {\bibfnamefont {P.~S.}\ \bibnamefont {Kirchmann}},\ }\bibfield  {title}
  {\bibinfo {title} {Expanding the momentum field of view in angle-resolved
  photoemission systems with hemispherical analyzers},\ }\href
  {https://doi.org/10.1063/5.0053479} {\bibfield  {journal} {\bibinfo
  {journal} {Review of Scientific Instruments}\ }\textbf {\bibinfo {volume}
  {92}},\ \bibinfo {pages} {123907} (\bibinfo {year} {2021})}\BibitemShut
  {NoStop}%
\bibitem [{\citenamefont {Miao}\ \emph {et~al.}(2026)\citenamefont {Miao},
  \citenamefont {Xu}, \citenamefont {Liang}, \citenamefont {Zhu}, \citenamefont
  {Cai}, \citenamefont {Xu}, \citenamefont {Wu}, \citenamefont {Gu},
  \citenamefont {Mao}, \citenamefont {Zhang}, \citenamefont {Zhang},
  \citenamefont {Yang}, \citenamefont {Wang}, \citenamefont {Peng},
  \citenamefont {Xu}, \citenamefont {Zhu}, \citenamefont {Li}, \citenamefont
  {Mao}, \citenamefont {Zhao}, \citenamefont {Liu},\ and\ \citenamefont
  {Zhou}}]{Miao_2026}%
  \BibitemOpen
  \bibfield  {author} {\bibinfo {author} {\bibfnamefont {T.}~\bibnamefont
  {Miao}}, \bibinfo {author} {\bibfnamefont {Y.}~\bibnamefont {Xu}}, \bibinfo
  {author} {\bibfnamefont {B.}~\bibnamefont {Liang}}, \bibinfo {author}
  {\bibfnamefont {W.}~\bibnamefont {Zhu}}, \bibinfo {author} {\bibfnamefont
  {N.}~\bibnamefont {Cai}}, \bibinfo {author} {\bibfnamefont {M.}~\bibnamefont
  {Xu}}, \bibinfo {author} {\bibfnamefont {D.}~\bibnamefont {Wu}}, \bibinfo
  {author} {\bibfnamefont {H.}~\bibnamefont {Gu}}, \bibinfo {author}
  {\bibfnamefont {W.}~\bibnamefont {Mao}}, \bibinfo {author} {\bibfnamefont
  {S.}~\bibnamefont {Zhang}}, \bibinfo {author} {\bibfnamefont
  {F.}~\bibnamefont {Zhang}}, \bibinfo {author} {\bibfnamefont
  {F.}~\bibnamefont {Yang}}, \bibinfo {author} {\bibfnamefont {Z.}~\bibnamefont
  {Wang}}, \bibinfo {author} {\bibfnamefont {Q.}~\bibnamefont {Peng}}, \bibinfo
  {author} {\bibfnamefont {Z.}~\bibnamefont {Xu}}, \bibinfo {author}
  {\bibfnamefont {Z.}~\bibnamefont {Zhu}}, \bibinfo {author} {\bibfnamefont
  {X.}~\bibnamefont {Li}}, \bibinfo {author} {\bibfnamefont {H.}~\bibnamefont
  {Mao}}, \bibinfo {author} {\bibfnamefont {L.}~\bibnamefont {Zhao}}, \bibinfo
  {author} {\bibfnamefont {G.}~\bibnamefont {Liu}},\ and\ \bibinfo {author}
  {\bibfnamefont {X.~J.}\ \bibnamefont {Zhou}},\ }\bibfield  {title} {\bibinfo
  {title} {{Expansion of momentum space and full $2\pi$ solid angle
  photoelectron collection in laser-based angle-resolved photoemission
  spectroscopy by applying sample bias}},\ }\href
  {https://doi.org/10.1063/5.0308292} {\bibfield  {journal} {\bibinfo
  {journal} {Review of Scientific Instruments}\ }\textbf {\bibinfo {volume}
  {97}},\ \bibinfo {pages} {033908} (\bibinfo {year} {2026})}\BibitemShut
  {NoStop}%
\bibitem [{\citenamefont {Gauthier}\ \emph {et~al.}(2026)\citenamefont
  {Gauthier}, \citenamefont {Frimpong}, \citenamefont {Armanno}, \citenamefont
  {Jabed}, \citenamefont {Goto}, \citenamefont {Hasse}, \citenamefont {Felser},
  \citenamefont {Gu}, \citenamefont {Ibrahim}, \citenamefont {L{\'e}gar{\'e}},\
  and\ \citenamefont {Boschini}}]{Gauthier_2026}%
  \BibitemOpen
  \bibfield  {author} {\bibinfo {author} {\bibfnamefont {N.}~\bibnamefont
  {Gauthier}}, \bibinfo {author} {\bibfnamefont {B.~K.}\ \bibnamefont
  {Frimpong}}, \bibinfo {author} {\bibfnamefont {D.}~\bibnamefont {Armanno}},
  \bibinfo {author} {\bibfnamefont {A.}~\bibnamefont {Jabed}}, \bibinfo
  {author} {\bibfnamefont {F.}~\bibnamefont {Goto}}, \bibinfo {author}
  {\bibfnamefont {V.}~\bibnamefont {Hasse}}, \bibinfo {author} {\bibfnamefont
  {C.}~\bibnamefont {Felser}}, \bibinfo {author} {\bibfnamefont
  {G.}~\bibnamefont {Gu}}, \bibinfo {author} {\bibfnamefont {H.}~\bibnamefont
  {Ibrahim}}, \bibinfo {author} {\bibfnamefont {F.}~\bibnamefont
  {L{\'e}gar{\'e}}},\ and\ \bibinfo {author} {\bibfnamefont {F.}~\bibnamefont
  {Boschini}},\ }\bibfield  {title} {\bibinfo {title} {Detecting the full
  photoemission cone from laser-based {ARPES} experiments by leveraging
  deflector technology},\ }\href {https://doi.org/10.1063/5.0324156} {\bibfield
   {journal} {\bibinfo  {journal} {Review of Scientific Instruments}\ }\textbf
  {\bibinfo {volume} {97}},\ \bibinfo {pages} {063901} (\bibinfo {year}
  {2026})}\BibitemShut {NoStop}%
\bibitem [{\citenamefont {Le}\ \emph {et~al.}(2026)\citenamefont {Le},
  \citenamefont {Obando-Guevara}, \citenamefont {Jin}, \citenamefont {Pfau},\
  and\ \citenamefont {Liu}}]{le_2026_zenodo}%
  \BibitemOpen
  \bibfield  {author} {\bibinfo {author} {\bibfnamefont {H.-T.}\ \bibnamefont
  {Le}}, \bibinfo {author} {\bibfnamefont {J.}~\bibnamefont {Obando-Guevara}},
  \bibinfo {author} {\bibfnamefont {D.}~\bibnamefont {Jin}}, \bibinfo {author}
  {\bibfnamefont {H.}~\bibnamefont {Pfau}},\ and\ \bibinfo {author}
  {\bibfnamefont {C.}~\bibnamefont {Liu}},\ }\href
  {https://doi.org/10.5281/zenodo.24735309} {\bibinfo {title} {Code and
  calibration database for: {A}ngular lensing and momentum reconstruction in
  magneto-{ARPES}}},\ \bibinfo {howpublished} {Zenodo, version 1.0.0} (\bibinfo
  {year} {2026}),\ \bibinfo {note}
  {\url{https://doi.org/10.5281/zenodo.24735309}}\BibitemShut {NoStop}%
\end{thebibliography}%

\end{document}